\documentclass[trackchanges,twocolumn]{aastex701}
\usepackage{amsmath}
\usepackage{xspace}
\usepackage{etoolbox}

\newcommand{\Mjup}{\mbox{$M_\mathrm{Jup}$}}

\newcommand{\Msun}{\mbox{$M_\odot$}}
\newcommand{\e}{{\langle}e{\rangle}}
\newcommand{\dwaic}{\ensuremath{\Delta \mathrm{WAIC}}\xspace}
\defcitealias{Segransan2026}{Gaia Collaboration, Ségransan et al.}

\makeatletter
\newread\mrtfile
\newcount\mrtn
\def\mrtpar{\par}
\def\mrtrow#1 #2 #3 #4 #5 #6 #7 #8 \mrtend{%
  \ifx\mrtrows\@empty\else\g@addto@macro\mrtrows{\\}\fi
  \g@addto@macro\mrtrows{#1 & $#3^{+#4}_{-#5}$ & $#6^{+#7}_{-#8}$ & #2}}
\newcommand{\loadmrt}[2][9999]{%
  \gdef\mrtrows{}%
  \openin\mrtfile=#2\relax
  \mrtn=0\relax
  \loop\ifnum\mrtn<20\relax    
    \read\mrtfile to\mrtline
    \advance\mrtn by 1\relax
  \repeat
  \mrtn=0\relax
  \loop
    \read\mrtfile to\mrtline
    \ifx\mrtline\mrtpar\else
      \advance\mrtn by 1\relax
      \expandafter\mrtrow\mrtline\mrtend
    \fi
    \ifeof\mrtfile \mrtn=#1\relax \fi
  \ifnum\mrtn<#1\relax
  \repeat
  \closein\mrtfile}
\def\mrtrowp#1 #2 #3 #4 #5 #6 #7 #8 #9\mrtend{%
  \ifx\mrtrows\@empty\else\g@addto@macro\mrtrows{\\}\fi
  \g@addto@macro\mrtrows{#1--#2 & #3 & #4--#5 & #6--#7 & #8--}%
  \mrtrowpp#9\mrtend}
\def\mrtrowpp#1 #2 #3 #4 #5 #6 #7 #8 \mrtend{%
  \g@addto@macro\mrtrows{#1 & #2 & #3--#4 & #5--#6 & #7--#8}}
\newcommand{\loadmrtp}[2][9999]{%
  \gdef\mrtrows{}%
  \openin\mrtfile=#2\relax
  \mrtn=0\relax
  \loop\ifnum\mrtn<28\relax    
    \read\mrtfile to\mrtline
    \advance\mrtn by 1\relax
  \repeat
  \mrtn=0\relax
  \loop
    \read\mrtfile to\mrtline
    \ifx\mrtline\mrtpar\else
      \advance\mrtn by 1\relax
      \expandafter\mrtrowp\mrtline\mrtend
    \fi
    \ifeof\mrtfile \mrtn=#1\relax \fi
  \ifnum\mrtn<#1\relax
  \repeat
  \closein\mrtfile}
\makeatother

\begin{document}

\title{Eccentricities of the Gaia DR4 Gold Sample: \\
Evidence for Distinct Giant and Super-Giant Planet Populations}

\correspondingauthor{Gregory J. Gilbert}
\email{ggilbert@caltech.edu}

\author[0000-0003-0742-1660]{Gregory J. Gilbert}
\affiliation{Department of Astronomy, California Institute of Technology, Pasadena, CA 91125, USA}
\email{ggilbert@caltech.edu}

\author[0000-0001-8638-0320]{Andrew W. Howard}
\affiliation{Department of Astronomy, California Institute of Technology, Pasadena, CA 91125, USA}
\email{ahoward@caltech.edu}

\author[0000-0002-9305-5101]{Luke B. Handley}
\altaffiliation{NSF Graduate Research Fellow}
\affiliation{Department of Astronomy, California Institute of Technology, Pasadena, CA 91125, USA}
\email{lhandley@caltech.edu}

\author[0000-0002-8965-3969]{Steven Giacalone}
\affiliation{Caltech/IPAC-NASA Exoplanet Science Institute, 1200 E.\ California Blvd., MC 100-22, Pasadena, CA 91125, USA}
\email{steveng@caltech.edu}

\begin{abstract}
From the more than two billion sources in Gaia DR4, Ségransan et al. (2026) identified a ``Gold'' sample of 1800 stars of $\sim$0.6--1.0 $M_\odot$ within 200 pc.  These stars have a single detected low-mass companion with a low likelihood of being a spurious detection ($\sim$1\%). The sample was selected for companions with masses $M_2 = 0.8$--120\,\Mjup\ and orbital periods of 300--3000 days. We fit the epoch astrometry with Keplerian models and combined the eccentricity posteriors using a hierarchical Bayesian population model. Compared to radial velocity surveys, the Gaia sample has true masses and uniform selection, but poorer eccentricity characterization per companion. 
Three companion classes are apparent in $e$--$M_2$ space. Giant planets ($M_2 \lesssim 6$\,\Mjup, $e \approx 0.1$--0.3) and super-giant planets ($M_2 \approx 3$--13\,\Mjup, $e \approx 0.45$--0.65) overlap in mass but separate in eccentricity.
Few companions populate the brown dwarf desert ($M_2 \approx 10$--40\,\Mjup). Above it, high-mass brown dwarfs and low-mass stars ($M_2 = 40$--120\,\Mjup) form a continuous population with $e \approx 0.1$--0.8. Metallicity patterns suggest that the low-mass edge of the brown dwarf desert is populated by the largest planets, not the smallest stars.
We fit a suite of parametric models to objects with $M_2 < 23$\,\Mjup, finding a modest preference for multi-component models over single-component models ($\dwaic \approx 12$). 
Earlier radial velocity studies hinted at structure in the giant planet distribution; Gaia astrometry adds independent evidence and suggests a gap in eccentricity between populations. 
Distinct populations would imply a threshold process, such as a planet massive enough to clear the gas near its orbit, so that the disk excites its eccentricity and no longer damps it.
\end{abstract}


\section{Introduction} 

Orbital eccentricity is a powerful tracer of the formation and evolution of low-mass companions. In the planetary regime, eccentricity increases with planet size and mass. Small planets in multi-planet systems have nearly circular orbits \citep{VanEylen2019}, planets larger than Neptune are about four times more eccentric than smaller planets \citep{Gilbert2025}, and giant planets more massive than Jupiter have broader eccentricity distributions than less massive planets \citep{ribas2007, Wright2009}. This pattern is consistent with planet formation theory. The protoplanetary disk damps the eccentricities of planets that are too small to open a gap \citep{TanakaWard2004, Cresswell2007}. For planets that open a gap, the disk can excite eccentricity instead \citep{Goldreich2003}, but in most simulations only to $e \lesssim 0.25$ \citep{papaloizou2001, DAngelo2006, duffell2015, ragusa2018}. Larger values, up to $e \approx 0.4$--0.75, have been found for planets that orbit inside a disk cavity \citep{Debras2021, Romanova2023}. The high eccentricities of many giant planets have therefore usually been attributed to processes after formation, such as planet--planet scattering \citep{Chatterjee2008, FordRasio2008, JuricTremaine2008, dong2026} and secular perturbations \citep{petrovich2016, weldon2025}. For giant planets, eccentricity also helps to distinguish ``bottom-up'' formation by core accretion \citep{Pollack1996} from ``top-down'' formation by gravitational instability \citep{Boss1997}, although it is a less direct probe of these mechanisms than trends in occurrence or host star metallicity \citep[e.g.,][]{FischerValenti2005, Fulton2021}.

Stellar binaries help to place planet populations in context. For solar-type primaries, tidal interactions circularize the orbits at periods below ${\sim}12$~days, and the eccentricity distribution at longer periods is broad and roughly flat \citep{raghavan2010}, with a mean of $0.31 \pm 0.04$ at periods of 11--1000~days \citep{duquennoy1991}. This breadth of the eccentricity distribution is the property that we compare with the planet populations below. 
For most systems, this distribution is largely invariant with host star mass \citep{abt2006, duchene2013, wu2025}, with significant departures standing out in systems with particularly massive (O- and B-type; \citealt{moe2017}) and low-mass (late M-type; \citealt{dupuy2011}) primaries. The binary eccentricity distribution is a stronger function of orbital period, with progressively wider orbits shifting to higher $e$ values \citep{tokovinin2020, hwang2022}. Binaries with moderate separations likely form via fragmentation of the protostellar disk, a process that can produce eccentric orbits at birth \citep{stamatellos2009, offner2023}. 

Very massive giant planets and brown dwarfs remain less well understood, due to their low occurrence rates and uncertainties over their dominant formation pathways \citep{grether2006, stevenson2023, zhang2025, cui2026, Segransan2026, thompson2026, vanzandt2026}. Several studies have explored the change in the $e$ distribution across this mass range. 
Direct imaging surveys of wide companions ($a \gtrsim 10$~au) have found evidence that giant planets and brown dwarfs have distinct $e$ distributions, with the former tending toward low $e$ and the latter exhibiting relatively uniform $e$ \citep{Bowler2020, nagpal2023, doo2023, roberts2026}. These observations provide evidence for a transition from planet-like eccentricities and formation to star-like eccentricities and formation somewhere between ${\sim}15-80\Mjup$. Similar results have been found for close-in companions ($a \sim 0.1$--1\,au) characterized by transit and/or radial velocity observations \citep{ma2014, gan2025, vowell2025, ferreira2026, subjak2026}. Long-baseline radial velocity surveys have recently provided insight into the population at intermediate separations ($a \sim 1$--10\,au), showing that not only do giant planets and brown dwarfs have distinct $e$ distributions, but that there is a gradual transition between the two \citep{Gilbert2026, blunt2026}, potentially hinting at an incremental change in formation physics or dynamical excitation mechanisms rather than a sharp one. Using Gaia DR3 astrometry, \citet{pennell2026} characterized the orbits of massive brown dwarfs orbiting a few au from their host stars, showing that they are dynamically similar to binary stars, but DR3 lacked sensitivity to planetary-mass objects. 

Structure within the planetary regime itself was proposed nearly two decades ago. \citet{ribas2007} found that radial velocity planets with $M \sin i \gtrsim 4$\,\Mjup\ have an eccentricity distribution similar to that of binary stars, whereas less massive planets have lower eccentricities, and that host star metallicity decreases with planet mass. They proposed two populations of giant planets that overlap in mass: a low-mass population formed by core accretion and a high-mass population formed by fragmentation. The eccentricity evidence had marginal significance, however, and it relied on minimum masses. Host star metallicity gives an independent test, because core accretion predicts metal-rich hosts and gravitational instability does not. Later studies also found lower host metallicities for planets above ${\sim}4$\,\Mjup\ \citep{santos2017}, and no metallicity enhancement above ${\sim}10$\,\Mjup\ \citep{schlaufman2018}. Whether the planetary regime contains two populations, and whether the change between them is gradual or abrupt, is therefore not established. The true masses and uniform selection of the Gaia DR4 sample permit a stronger test.

The recent publication of Gaia Data Release 4 greatly increases the number of known giant planets, brown dwarfs, and low-mass stellar companions at separations of 1--4\,au \citep{sozzetti2026}.\footnote{We recognize that other papers exploring the eccentricities of these companions have emerged since the release of DR4, most notably \citet{bowler2026}. Because that paper was written independently and in parallel with this paper, we defer a robust comparison between the two analyses to future work.} In the planetary regime, the number of companions is comparable to that of the largest radial velocity samples, such as the 178 planets of the California Legacy Survey \citep{Rosenthal2021}. The advantages of the Gaia sample are its true masses, its single well-defined selection, and its large number of planets above a few Jupiter masses.  In this paper, we leverage the Gaia DR4 ``Gold sample'' of 1800 low-mass companion candidates \citepalias{Segransan2026} to characterize giant planets, brown dwarfs, and low-mass stars in the companion mass -- eccentricity plane. Applying a hierarchical Bayesian analysis, we search for structure in the eccentricity distribution as a function of companion mass $M_2$, with additional analysis of companion-to-host mass ratio $q = M_2/M_1$ and host star metallicity [M/H]. 
We find two populations of planets that divide near 4\,\Mjup, as \citet{ribas2007} proposed, but the more massive population differs from binary stars in both eccentricity and metallicity.
We refer to three classes of companions that come from our analysis of the data: giant planets ($M_2 \lesssim 6$\,\Mjup, $e \approx 0.1$--0.3), super-giant planets ($M_2 \approx 3$--13\,\Mjup, $e \approx 0.45$--0.65), and high-mass brown dwarfs and low-mass stars (BD+LMS; $M_2 > 40$\,\Mjup). The brown dwarf desert ($M_2 \approx 10$--40\,\Mjup) lies between the planets and the BD+LMS population.
The giant and super-giant planets overlap in mass and are separated by eccentricity.

This paper is outlined as follows. In Section~\ref{sec:gaiagold}, we describe the sample involved in our analysis. In Section~\ref{sec:astrometry}, we outline our astrometric fitting method. In Section~\ref{sec:ecc_bias}, we explore possible influences arising from detection bias and eccentricity. In Section~\ref{sec:population}, we outline our population modeling framework and present our results. In Section~\ref{sec:model_comparison}, we present a comparison of different models and discuss how model selection influences our findings. In Section~\ref{sec:discussion}, we provide a discussion of our findings, including implications for planet formation theory. In Section~\ref{sec:conclusions} we provide concluding remarks.

\section{The Gaia Gold Sample} \label{sec:gaiagold}

In the large corpus of papers describing Gaia DR4 released on 2026 December 2, \citetalias{Segransan2026} (\citeyear{Segransan2026}) described a distilled ``Gold sample'' of 1800 stars, each with a single, low-mass orbiting companion deemed to be of particularly high reliability and suitable for high-precision measurements.  We adopted this sample for this study of planet and brown dwarf eccentricities.  The gold stars were selected from the ``K1A0'' sample, which is defined as the set of objects with only a single orbiting companion detected per star and stellar motion characterized by proper motion only, with no acceleration or jerk detected.  The stars have a color $G-G_{\rm RP}$ = 0.52--1.02, which selects for G9 to M1.5 dwarfs.
Only nearby stars (within 200\,pc) with companion masses $M_2 < 120$\,\Mjup\ and orbital periods $P = 300$--3000\,d were included.  Quality cuts were imposed on parallax, significance of the photocenter orbit, and significance of astrometric detection to produce a high-quality sample. The strict cuts removed a spurious pile-up near $e \approx 1$ and near $P = 1$\,yr, but the paper did not make a direct cut on $e$. The 66-month baseline of DR4 ($\sim$2000 d) does not fully cover orbits with $P$ = 2000--3000\,d, so orbital fits have correlated $e$ and $P$ in this regime.  Short-period orbits with $P < 300$\,d are excluded because the astrometric signal is weaker.
Eccentricities for individual orbits are poorly constrained at low mass (median $\sigma_e=0.17$ below $23\,M_{\rm Jup}$, versus 0.02 above), which we account for with a hierarchical analysis.
The main source of false positives in this mass regime comes from near-equal-flux binaries.  These were excluded with cuts on the host's height above the main sequence, corrected for metallicity, such that a model predicts only 1.3\% bright-companion contamination at the model threshold of $P_\mathrm{dark} > 0.9$ and $C_\mathrm{bright} < 0.1$.  \citetalias{Segransan2026} (\citeyear{Segransan2026}) state that the 566 companions below 13\,\Mjup\ are ``considered as good as confirmed because the twin-binary scenario can essentially be ruled out.''

Gaia stars with K1A0 orbital solutions were released in the table \texttt{gaiadr4.\allowbreak nss\_\allowbreak orbital\_\allowbreak alternative\_\allowbreak validation\_\allowbreak criteria\_\allowbreak k1\_\allowbreak a0} in the ESA Gaia Archive\footnote{\url{https://gea.esac.esa.int/archive/}}, which also gives the gold-sample flag defined by \citetalias{Segransan2026} (\citeyear{Segransan2026}). We selected the Gaia Gold sample with an ADQL query for \texttt{gold\_sample} = true, which returned 1800 sources, and joined these to \texttt{gaiadr4.\allowbreak nss\_\allowbreak two\_\allowbreak body\_\allowbreak orbit} on \texttt{source\_id} to obtain the orbital parameters measured by the Gaia team.
We queried the DR4 epoch astrometry for each star in our sample from the ESA Gaia Archive on 2026 December 3, making use of its DataLink service (retrieval type \texttt{EPOCH\_ASTROMETRY}, data structure \texttt{DATAMODEL\_GAIA}, VOTable format), one request per DR4 \texttt{source\_id}. 
The median Gaia Gold sample target had $N_\mathrm{FOV} = 73$ field-of-view visits (sometimes referred to as ``transits'')  and a per-visit uncertainty in the along-scan direction of $\sigma = 32$\,$\mu$as.  The 90\% ranges (5th to 95th percentiles) for these quantities are $N_\mathrm{FOV}$ = 45--126 and $\sigma = 24$--48\,$\mu$as.

\section{Astrometric fitting} \label{sec:astrometry}

We fit Gaia DR4 epoch astrometry using the methods in \cite{Handley-CLSGaiaI}.  This approach was developed for \cite{Handley-CLSGaiaII} to study the mutual inclinations of giant planets known from prior radial velocity studies.  In brief, the method maximizes the likelihood of a time-series of astrometric measurements from Gaia (epoch astrometry) using a model that accounts for the parallactic motion of the Gaia spacecraft, the sky position, distance, and linear motion of the target star, and the gravitational effects of a planet orbiting the target star.
The model has stellar, instrumental, and orbital parameters.
The stellar parameters $\theta^{\star} = \{ M_1, \alpha,\delta, \mu_\alpha, \mu_\delta , \varpi\}$ describe the primary star's mass ($M_1$), sky coordinates ($\alpha,\delta$), proper motion ($\mu_\alpha, \mu_\delta$), and parallax ($\varpi$).  
For astrometry-only fits (no RVs), the only instrumental parameter is $\theta^\mathrm{inst} = \{ \log\sigma_\mathrm{ast}\}$, where $\sigma_\mathrm{ast}$ is a jitter parameter added in quadrature with the per-visit astrometric uncertainties.
The parameters describing the companion's orbit are 
\begin{equation}
    \theta^{\text{orb}} = \{ M_2,\log P, t_p,\cos i_{\text{orb}},\Omega,\sqrt{e} \cos \omega,\sqrt{e} \sin \omega\},
\end{equation}
where the companion has mass $M_2$ and orbital period $P$, with the latter  sampled to enforce a log-uniform prior.
The eccentricity $e$ and argument of periapsis $\omega$ are parameterized by $\sqrt{e}\cos\omega$ and $\sqrt{e}\sin\omega$ so that the pair can be sampled uniformly over a disk, avoiding an eccentricity bias.  Similarly, $\cos i_{\text{orb}}$ is sampled so that orbital inclinations $i_{\text{orb}}$ are drawn uniformly over a sphere rather than biased toward edge-on configurations.  The orbital phase is parameterized by a time of periastron passage $t_p$, and the longitude of the ascending node is $\Omega$. We did not include the effects of flux contamination by the secondary companion ($\epsilon$ in \citealt{Handley-CLSGaiaI}), as it is assumed to be negligible ($<10^{-4}$; \citealt{Winn2022,Pecaut2013}) for the planets and brown dwarfs that are the focus of this work. For each host star, we placed a Gaussian prior on $M_1$ using the values reported by Gaia DR4. For 1729 out of 1800 targets, these were the PARSEC isochrone masses in the \texttt{nss\_masses} table. For the remaining 71 targets, we used the Gaia FLAME mass (47 targets), or where the FLAME mass was unavailable or its metallicity input was unreliable (24 targets), we adopted the empirical color--mass estimate of \citetalias{Segransan2026} (\citeyear{Segransan2026}). We calibrated both alternatives to the isochrone mass by multiplying them by the median ratio of the isochrone mass to the alternative mass, among targets with both mass estimates available, and inflated their uncertainties to include the scatter in this ratio. The mathematical details of the model's computation of along-scan astrometric displacements using the Thiele-Innes formalism to compute the astrometric likelihood $\mathcal{L}_{\text{ast}}$ are described in Section 3 of \cite{Handley-CLSGaiaI}.

The priors for all parameters are given in Table \ref{tab:orbit_priors}. For some parameters (e.g., $P$), we also bounded the prior at $\pm10\sigma$, using the mean and uncertainty reported in \citetalias{Segransan2026} (\citeyear{Segransan2026}). These bounds were applied to improve sampling efficiency by shrinking the prior volume; they had no effect on the inferred posteriors.

\begin{table}
\centering
\caption{Priors for astrometric orbit fits.}
\label{tab:orbit_priors}
\begin{tabular}{lll}
\hline
Parameter & Unit & Prior \\
\hline
$M_1$ & $M_\odot$ & $\mathcal{N}(M_1^{\rm cat}, \sigma(M_1^{\rm cat}))$ \\
$a_p$ & au & $\log\mathcal{U}(10^{-6}, 10^{4})$ \\
$P$ & d & $\log\mathcal{U}(1, 10^{5})$ \\
$e$ & & $\mathcal{U}(0, 1)$ \\
$\omega$ & rad & $\mathcal{U}(0, 2\pi)$ \\
$\Omega$ & rad & $\mathcal{U}(0, \pi)$ \\
$\cos i_\mathrm{orb}$ & & $\mathcal{U}(-1, 1)$ \\
$t_c$ & d & uniform over one period \\
\hline
$\varpi$ & mas & $\mathcal{U}(0, 1000)$ \\
$\Delta\alpha^*, \Delta\delta$ & mas & $\mathcal{U}(-100, 100)$ \\
$\mu_{\alpha^*}, \mu_\delta$ & mas\,yr$^{-1}$ & $\mathcal{U}(-10^{5}, 10^{5})$ \\
$\sigma_{\rm jit}$ & mas & $\mathcal{N}(0, 1)$, truncated to $[0, 10]$ \\
\hline
\end{tabular}
\tablecomments{To ease interpretation, priors listed here are for orbital elements. For computational efficiency, the actual sampling for some quantities was performed in an alternate basis with mathematically equivalent priors (e.g. $\{e,\omega\}$ versus $\{\sqrt{e}\sin\omega,\sqrt{e}\cos\omega\}$).}
\end{table}

The outlier rejection process for the epoch astrometry is identical to that described in Section 3.2 of \citet{Handley-CLSGaiaII}. Epochs with less than three reliable CCD measurements are excluded, with outlier CCD measurements being masked within each epoch thereafter. A single measurement per epoch is computed by taking an inverse-variance-weighted mean of the remaining CCDs.

We sampled from the posterior using dynamic nested sampling, as implemented by \texttt{dynesty} \citep{Skilling2004, dynesty2020}. Each sampling run produced a minimum effective sample size of 10,000. We visually inspected a representative sample of several hundred orbit fits and posterior pairs plots, finding no obvious defects.

Overall, our astrometric orbit fits yielded good agreement with the values reported by \citetalias{Segransan2026} (\citeyear{Segransan2026}). To compare our orbit fits to theirs, we computed the bias of each parameter as the median, over all targets, of the difference between our posterior median and the Gaia DR4 team's reported value. We also computed the coverage, that is the fraction of targets for which the Gaia DR4 team's reported value lies within our central 68\% or 95\% credible interval. Strictly speaking, these sort of bias and coverage calculations are only applicable when comparing to known, ``ground truth'' values (e.g., via injection-and-recovery tests with simulated data). Nevertheless, the quantity provides a useful check for our methods. Bias and coverage are reported in Table \ref{tab:orbit_bias}.

\begin{table}
\centering
\caption{Bias and coverage of our orbit fits relative to the catalog values of \citetalias{Segransan2026} (\citeyear{Segransan2026}).}
\label{tab:orbit_bias}
\begin{tabular}{lccc}
\hline
Parameter & Bias & 68\% coverage & 95\% coverage \\
\hline
$P$ & $+0.02\%$ & 0.77 & 0.93 \\
$t_p$ & $+0.005$ d & 0.84 & 0.95 \\
$e$ & $-0.004$ & 0.79 & 0.94 \\
$\omega$ & $-0.03^\circ$ & 0.83 & 0.93 \\
$i$ & $+0.002^\circ$ & 0.83 & 0.95 \\
$\Omega$ & $-0.04^\circ$ & 0.82 & 0.93 \\
$a_0$ & $-0.5\%$ & 0.74 & 0.92 \\
$M_1$ & $-0.0001\,M_\odot$ & 0.99 & 1.00 \\
$M_2$ & $-0.7\%$ & 0.81 & 0.94 \\
\hline
\end{tabular}
\tablecomments{Coverage values somewhat above nominal are expected when comparing different fits to the same data, rather than the strict case of comparing fits to data to known, ground-truth values.}
\end{table}

Although our fits were in close agreement with the Gaia DR4 team's reported values, at low $S/N$ we identified small but significant differences in $e$, $a_0$, and $M_2$. We defined signal-to-noise as
\begin{equation}
\label{eq:snr}
S_N = \frac{a_0 \sqrt{N_\mathrm{FOV}}}{\sigma} ,
\end{equation}
where $N_\mathrm{FOV}$ is the number of visits, $\sigma$ is the median astrometric uncertainty, including jitter. At $S/N < 15$ the median offsets (ours - Gaia team) were $\Delta e = -0.09$ ($0.5 \sigma$), $\Delta a_0 = -14\%$ ($0.9 \sigma$), and $\Delta M_2 = -15\%$ ($1.0 \sigma$). We investigated these offsets using injection-and-recovery tests and determined that the most likely cause was that the Gaia DR4 astrometry fits used linearized fits for some parameters (which greatly improves computational efficiency, with little loss of accuracy) whereas we did not. Based on these injection-and-recovery tests, we believe that our non-linearized orbital solutions are more accurate.  These small discrepancies do not affect the conclusions of this paper.

Our astrometric orbits fits produced 42 objects with $M_2$ or $P$ outside the ranges reported by \citepalias{Segransan2026}  (\citeyear{Segransan2026}); we removed these objects from our sample. These cuts removed 26 objects with $P > 3000$\,d, 15 objects with $M_2 > 120~\Mjup$, and one object with $M_2 < 0.8~\Mjup$ (Gaia DR4 1389639215538347136; $M_2 = 0.66 \pm 0.20~\Mjup$). Four objects were excluded because of their long periods and high masses. Our final sample consists of 1758 objects, nearly $98\%$ of the Gold sample, and all but one planet.

\section{Detection sensitivity and eccentricity bias}\label{sec:ecc_bias}

The Gold sample was selected according to the statistical significance of the astrometric orbit. Two consequences are relevant here. First, the probability of selection depends on eccentricity. Second, the measured eccentricities of the selected systems are biased.  We quantified both effects by injecting the astrometric displacements from Keplerian orbits into simulated data and attempting to recover them.   
These effects are a function of the angular semimajor axis of the photocenter of the orbit,
\begin{equation}
a_0 = \varpi\,\frac{M_2}{M_1 + M_2}\,a ,
\end{equation}
where $a$ is the semimajor axis of the relative orbit, which follows from Kepler's third law.

\subsection{Simulations}
For each of the 1,800 Gold systems, we simulated astrometric time series using the actual observing times and scan angles, and Gaussian noise with standard deviation $\sigma$. The period, companion mass, host mass, and parallax were held at the catalog values. The eccentricity was assigned values as $e_\mathrm{true} = 0, 0.1, \ldots, 0.9$, each with five random choices of orientation and orbital phase, giving 90,000 simulated systems. We fitted each time series with a single-Keplerian model, using a period search followed by a local optimization, with $e \leq 0.97$. We adopted the detection criteria of the DR4 exoplanet pipeline, with the thresholds of the strict sample \citepalias{Segransan2026}: an orbit is detected if the false-alarm probability of the highest periodogram peak is below 0.01, and if the Bayesian Information Criterion favors the Keplerian model over the model with no orbit by
$\Delta\mathrm{BIC} > 5$.
A detected system is ``selected'' if the solution also satisfies the selection cuts of the strict sample: $a_0/\sigma_{a_0} > 2$ and $f_m < 0.5$. We did not simulate the remaining step of the Gold selection, the preference for the single-Keplerian model over models with an acceleration or jerk. We also performed two additional sets of simulations. The first had many more realizations of the 28 systems with $S_N < 15$ at high eccentricity (4,928 systems), where few are selected. The second had $S_N$ fixed at values between 10 and 60, and the scan geometries of a separate sample of 200 stars (150,300 systems), to check whether the results are specific
to the Gold stars.

\subsection{Detection sensitivity}

\begin{figure*}
\centering
\includegraphics[width=\textwidth]{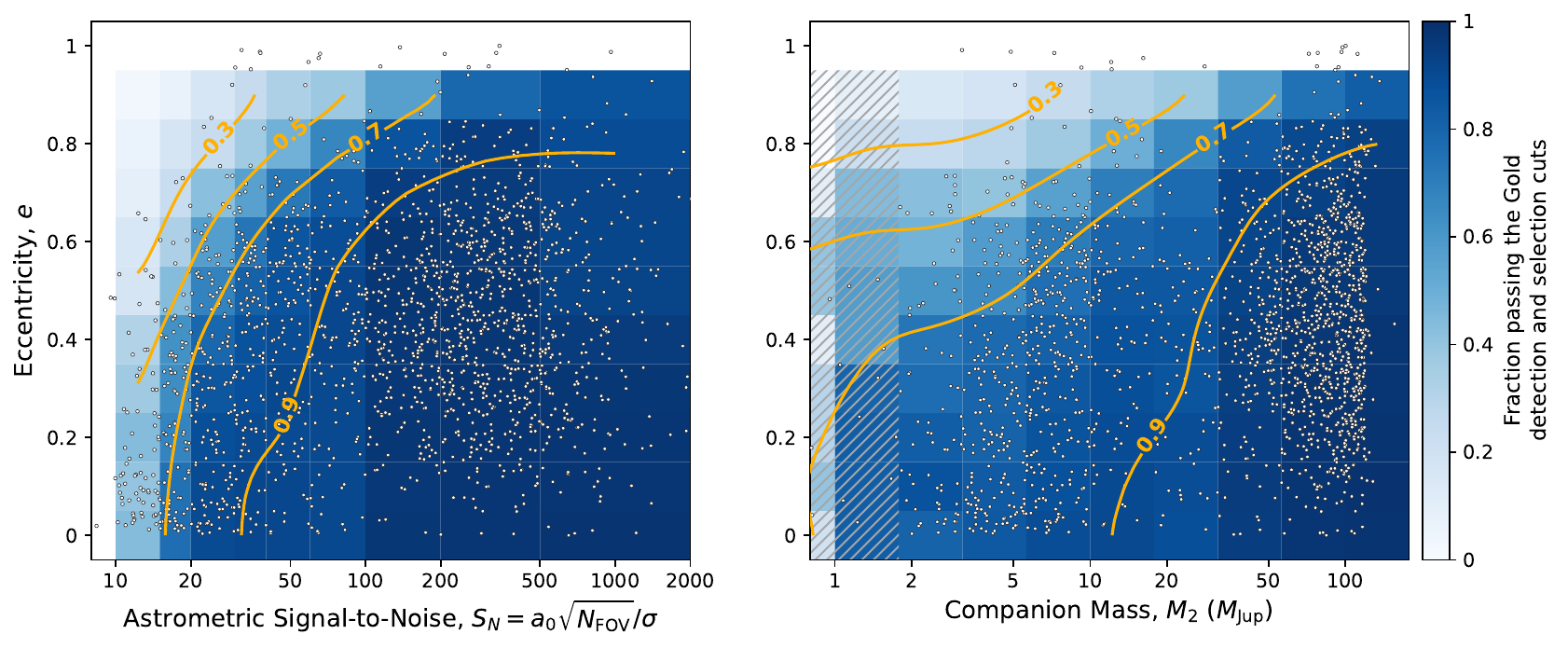}
\caption{A simulation of the sensitivity of detection and selection for the Gaia Gold sample.  The plot does not represent detection completeness, which depends on the parent sample of stars.  The color scale conveys the fraction of simulated systems that pass the Gold detection and selection cuts, as a function of true eccentricity and either the astrometric signal-to-noise ratio (left) or the companion mass (right).  The contours show the fraction of detected systems that pass the selection cuts, after smoothing. Hatching identifies cells with fewer than 50 simulated systems and higher uncertainty. Each simulated system is a Gold system with its specific scan geometry, period, and masses, and an assigned eccentricity. The points are our measurements for the Gold systems: the posterior mode of the eccentricity and the posterior median of the mass. Two systems with $S_N > 2000$ and one with $M_2 = 0.66~M_\mathrm{Jup}$ are beyond the edges.}
\label{fig:ecc_sens}
\end{figure*}

Figure~\ref{fig:ecc_sens} shows the results of the simulations. Nearly all of the simulated orbits were detected (99\%), but only 84\% were selected. The losses are due to one cut in particular: more than 99.9\% of the rejected systems failed the requirement $a_0/\sigma_{a_0} > 2$, and for 99\% of them it was the only failure. The rejected fits have a median eccentricity of 0.97, the maximum allowed value. In such a fit, a brief periastron excursion coincides with one or two discrepant data points, leaving $a_0$ nearly unconstrained.

The probability of selection depends on both $S_N$ and eccentricity. Circular orbits were selected 44\% of the time for $S_N = 10$--15, 90\% for $S_N = 20$--30, and 98\% for $S_N > 200$. For $e_\mathrm{true} = 0.9$ the corresponding rates were 3\%, 16\%, and 79--86\%. Evidently, the selection disfavors eccentric orbits even when the signal is strong: for $S_N = 100$--200, only 56\% of the orbits with $e_\mathrm{true} = 0.9$ were selected. The right panel of Figure \ref{fig:ecc_sens} shows the same results as a function of companion mass. For $e_\mathrm{true} = 0.9$, the selected fraction rises from 18\% at 3--6~$M_\mathrm{Jup}$ to 82\% above 100~$M_\mathrm{Jup}$. For circular orbits, it is between 80\% and 98\% for all masses above 1.8~$M_\mathrm{Jup}$. Most of the Gold systems reside where the selection probability exceeds 90\%. The exceptions are those with $S_N$ below about 50.

These fractions have a specific meaning. They answer the question: if a given Gold system had a different eccentricity, would it still have been selected? They do not represent the survey completeness of the Gold sample, because the simulated systems inherit the periods, masses, and host stars of the systems that were actually detected.

\paragraph{Eccentricity bias.}

\begin{figure*}
\centering
\includegraphics[width=\textwidth]{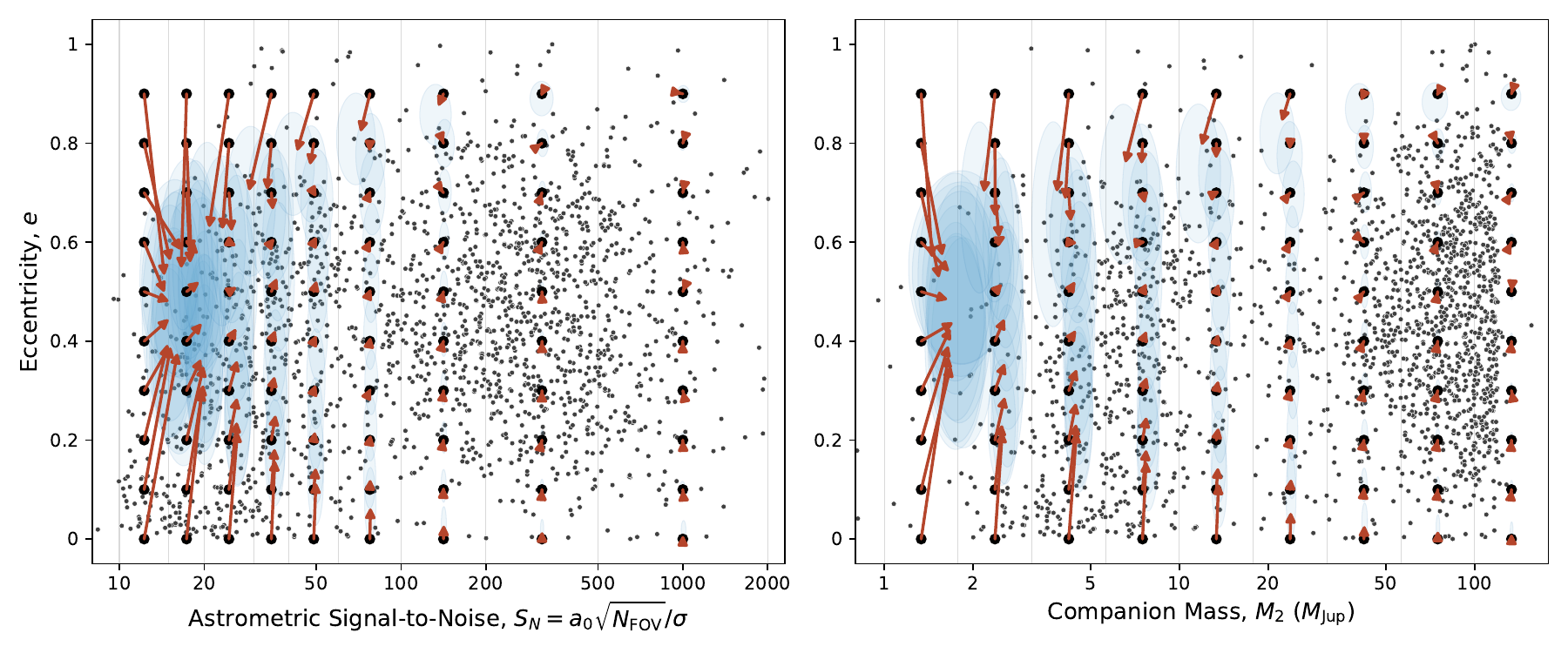}
\caption{Eccentricity bias for the simulated systems that pass the Gold detection and selection cuts.  The bias against nearly circular orbits for low signal-to-noise astrometric detections is due to Lucy-Sweeney bias, while the bias against very high eccentricity is due to rejection of low-significance orbits by the DR4 Strict cuts imposed on the Gold sample. (The latter bias is not applicable more generally.)  Each black dot marks the true eccentricity and the center of a bin of signal-to-noise ratio (left) or companion mass (right) for a set of simulated astrometric orbits. The arrow points to the median of the fitted values of the simulated Gold systems, and the blue ellipse spans the 16th to 84th percentiles. The gray points are our measurements for the actual Gold systems, as in Figure~\ref{fig:ecc_sens}, and the vertical lines are the bin edges. \textit{Left.}---The horizontal component of each arrow is the change in $S_N$ implied by the fitted $a_0$. 
One Gold system, with $S_N \approx 2800$, is beyond the right edge. \textit{Right.}---The arrow ends at the mass implied by the fitted $a_0$ and period. For all cells of the lowest mass bin (1--1.78\,\Mjup, the leftmost column), the simulated hosts are the Gold systems with companions of 1.78--5.6\,\Mjup, with the companion mass reduced to fall within the bin, because only 11 Gold companions have lower masses. One Gold system, with $M_2 = 0.66~M_\mathrm{Jup}$, is beyond the left edge.}
\label{fig:ecc_bias}
\end{figure*}

Figure~\ref{fig:ecc_bias} shows the difference between the fitted and true eccentricities, $\Delta e = e_\mathrm{fit} - e_\mathrm{true}$, for the selected systems. Low eccentricities are overestimated and high eccentricities are underestimated. The crossover is near $e_\mathrm{true} = 0.5$. For circular orbits, the median $\Delta e$ is $+0.38$ for $S_N = 10$--15, $+0.22$ for $S_N = 20$--30, $+0.07$ for $S_N = 60$--100, and no larger than $+0.03$ for $S_N > 100$. For $e_\mathrm{true} = 0.9$ the corresponding values are $-0.37$, $-0.27$, $-0.08$, and $-0.03$. The simulations with fixed $S_N$ and different stars gave similar results suggesting that the bias is mainly a function of $S_N$ and eccentricity. The right panel shows the implications for companions of different masses. For circular orbits the median $\Delta e$ is $+0.22$ for 1.8--5.6~$M_\mathrm{Jup}$, $+0.11$ for 10--18~$M_\mathrm{Jup}$, and at most $+0.02$ above 56~$M_\mathrm{Jup}$. The masses themselves are affected less: $|\Delta\log_{10} M_2| < 0.06$ for masses above 1.8~$M_\mathrm{Jup}$.

The opposite signs of the bias at low and high eccentricity have different origins. For a nearly circular orbit, the data constrain the two components of the vector $(\sqrt{e}\cos\omega, \sqrt{e}\sin\omega)$. Noise in either component lengthens the vector, and the eccentricity is its length; hence the fitted eccentricity of a circular orbit is always positive \citep{LucySweeney1971,Zakamska2011}. For a highly eccentric orbit, most of the information is concentrated near periastron, where there are usually few data points, and a less eccentric orbit fits nearly as well. The selection cuts also play a role. Without them, the median $\Delta e$ of the detected circular orbits with $S_N = 10$ and the correct period would be $+0.95$ rather than $+0.43$, owing to the many fits that end up at the maximum eccentricity.

\section{Population modeling} \label{sec:population}

We now turn to the primary question of our analysis: what is the relationship between companion mass $M_2$ and eccentricity $e$? Throughout this analysis, we define three nominal object classes: planets $(M_2 < 10~\Mjup)$, the brown dwarf desert ($M_2 = 10$--40,\Mjup), and brown dwarfs/low-mass stars (BD+LMS; $M_2 = 40$--120\,\Mjup).

\begin{figure}
    \centering
    \includegraphics[width=\columnwidth]{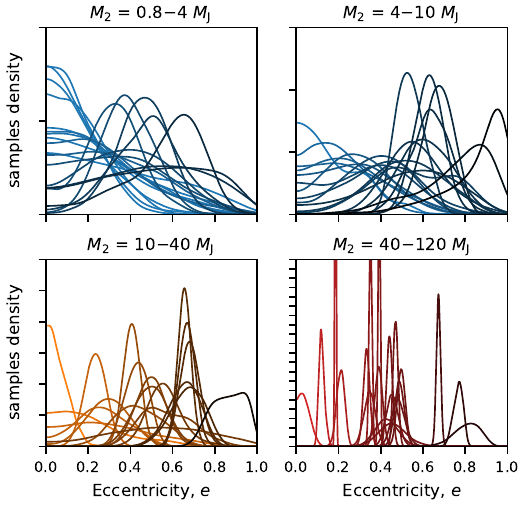}
    \caption{Per-object eccentricity posteriors from astrometric orbit fitting. Each panel displays 20 randomly drawn objects, with posteriors smoothed by a Gaussian kernel density estimate with bandwidth $\Delta e = 0.3\sigma_e$. Objects are grouped into four physically representative mass bins, with colors corresponding to object type: planets (blue, top), brown dwarf desert (orange, bottom left), and BD+LMS (red, bottom right).}
    \label{fig:individual_ecc_draws}
\end{figure}

Astrometric orbit fitting of planets with Gaia-quality measurements returns only broad, non-Gaussian posterior constraints on per-object eccentricities (see Figure \ref{fig:individual_ecc_draws}), so a hierarchical model is necessary. Hierarchical Bayesian modeling is the standard method in the community for inferring population eccentricity distributions for exoplanets and brown dwarfs \citep[e.g.,][]{VanEylen2019, Bowler2020, SagearBallard2023, Gilbert2025}.

The key advantage of hierarchical Bayesian modeling is that by using the full set of posterior samples for each object (rather than summary statistics such as mean and standard deviation), all available information is retained, and the shortcomings of uncertain per-object measurements can be overcome by analyzing a sufficiently large sample \citep{Hogg2010, Gelman2014}. Even in cases where confident claims about individual objects cannot be made, confident inference about population trends can still be performed. The key drawback of hierarchical Bayesian modeling is that it is technically difficult to implement and posterior inferences are by definition model-dependent. Thus, the results of hierarchical modeling can be less transparently interpretable compared to simpler methods such as histograms or kernel density estimates.

In order to build intuition and confidence in our models, in this section we present a series of increasingly sophisticated analyses. In \S\ref{subsec:simple_model}, we explore the observed eccentricities using simple summary statistics, without correcting for detection biases or selection effects. In \S\ref{subsec:1d_model}, we fit a one-dimensional hierarchical model to eccentricity distributions for independent slices in $M_2$, correcting for biases which might skew inferred eccentricities.  Finally, in \S\ref{subsec:2d_model} we fit a two-dimensional hierarchical model to the full Gaia Gold sample and recover the joint $p(e,M_2)$ surface.

\subsection{Eccentricities of the uncorrected sample} \label{subsec:simple_model}

We began by using simple methods to explore the astrometry-derived eccentricities without correcting for detection biases or selection effects. As such, the quantities reported in this section should be interpreted as illustrative rather than definitive.

\begin{figure}
    \centering
    \includegraphics[width=\columnwidth]{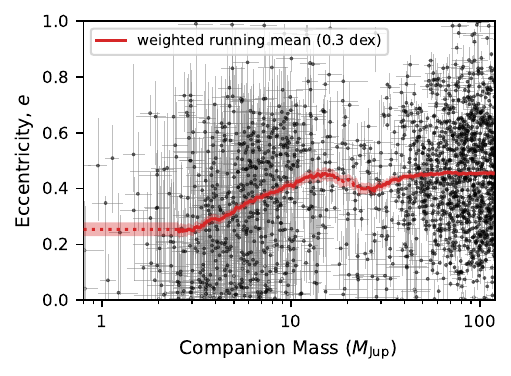}
    \caption{Eccentricity as a function of companion mass. Each point represents the half-sample mode of the eccentricity posterior for a single object, derived from our astrometric orbit fits; error bars represent the 68\% highest density interval. The red line shows the weighted running mean for a window of width $\Delta M_2/\Mjup = 0.3$ dex. The dashed line regions are where $N_{\rm obj} < 100$ in the window, fixed to a constant value below $2.5~\Mjup$; the shaded region shows the 16th--84th percentile confidence interval on the mean. The mean eccentricity rises steadily from 4 to 10~\Mjup, holding mostly constant above 10~\Mjup with a small dip in the brown dwarf desert. Completeness corrections were not applied to these calculations.}
    \label{fig:scatter_plot_modes}
\end{figure}

Figure \ref{fig:scatter_plot_modes} plots the eccentricities of individual objects in the Gaia Gold sample. Points show the half-sample mode \citep{BickelFruehwirth2005}, and error bars show the $68\%$ highest density interval. The advantage of using the mode over the median is that it is better able to report eccentricities with maxima near or at zero. If true eccentricity is near zero,  measurement uncertainty will bias observations high \citep{LucySweeney1971}, making the mode a more robust estimator.

Taking a weighted running mean of the individual object eccentricities revealed a clear trend. From $M_2 = 4 - 10~\Mjup$, mean eccentricity rises from $\e \approx 0.26 \pm 0.02$ to $\e \approx 0.45 \pm 0.01$; above 10\,\Mjup, mean eccentricity holds mostly steady, except for a small dip in $\e$ in the brown dwarf desert. The difference in mean eccentricity between $M_2 < 4~\Mjup$ and $M_2 > 10~\Mjup$ was detected at $9.6 \sigma$ significance.

\subsection{1D hierarchical model} \label{subsec:1d_model}

To better resolve the shape of the eccentricity distribution $p(e)$ as a function of $M_2$, we next fit a 1D hierarchical Bayesian model, following the formalism of \citet{Hogg2010}. The likelihood function for the eccentricity distribution is
\begin{equation}
\ln \mathcal{L}(\boldsymbol{\alpha}) = \sum_{n=1}^{N}
\ln\left[
    \frac{1}{D_n}
    \frac{1}{K}
    \sum_{k=1}^{K}
    \frac{p(e_{nk};\boldsymbol{\alpha})}{p_0(e_{nk})}
\right], \\
\label{eq:1D_likelihood}
\end{equation}
where $e_{nk}$ is the set of $K$ posterior eccentricity samples for $N$ companions produced by our astrometric orbit fits. The factor $p_0(e)$ is the uninformative ``interim'' prior on $e$ applied during astrometric orbit fitting and $p(e;\boldsymbol{\alpha})$ is the informative ``updated'' population distribution we wish to infer. The quantity $\boldsymbol{\alpha}$ is the vector of hyper-parameters describing the population distribution. The factor $D_n$ corrects for Gaia DR4 sensitivity biases, i.e. the probability that an object of a given signal-to-noise $S_n$ and eccentricity drawn from the population $p(e;\boldsymbol{\alpha})$ would be detected and selected for the Gold sample. This correction factor is defined as
\begin{equation}
D_n = \int p(e;\boldsymbol{\alpha})
 \left[\frac{1}{K} \sum_{k=1}^{K} P_{\rm gold}(S_{nk}, e)\right]\,d e,
\label{eq:detection_weight}
\end{equation}
where $S_{nk}$ are the posterior signal-to-noise samples of companion $n$; $P_{\rm gold}(S, e)$ is the fraction of simulated companions with signal-to-noise $S$ and eccentricity $e$ that are detected and pass the Gold sample selection cuts, i.e. our sensitivity map as determined from injection-and-recovery in \S \ref{sec:ecc_bias}. The outer integral averages this sensitivity over the population model $p(e;\boldsymbol{\alpha})$.

To compute $P_{\rm gold}$ for use in Equation \ref{eq:detection_weight}, we interpolated our coarsely binned sensitivity map (Figure \ref{fig:ecc_sens}) to a fine grid over $S$ and $e$. We then smoothed the map with a Gaussian filter of width $\sigma_{S} = 0.05$ dex and $\sigma_e$ = 0.05. We set a floor on the sensitivity at $P_{\rm gold} = 0.1$ in order to avoid amplifying sampling noise for low S/N, high-e targets, of which there were few actual detections. At $S = 15$, this affects targets with $e \gtrsim 0.8$, which is most impactful for objects with $M_2 \lesssim 4~\Mjup$. However, from studies of Doppler detected giant planets near $P =300 - 3000$ days \citep{Gilbert2026}, we expect few such planets to exist in nature. We ran our analysis both with and without this floor, and found that our results were qualitatively unchanged by its inclusion.

Following \citet{Gilbert2025} and \citet{Gilbert2026}, we adopted a flexible non-parametric model for $p(e;\boldsymbol{\alpha})$ which describes the eccentricity distribution as a regularized histogram \citep{Masuda2022}. For a histogram with $J$ equal-width bins, the function is
\begin{equation}
p(e;\boldsymbol{\alpha}) = \exp(\alpha_j) \quad \text{for } e_j < e \leq e_{j+1},
\label{eq:1D_histogram}
\end{equation}
where the hyper-parameters $\boldsymbol{\alpha}$ are the logarithmic bin heights and ${\{e_j,e_{j+1}\}}$ are the fixed locations of the histogram bin edges such that each bin has width $\Delta e = 1/J$.

To ensure proper normalization of the probability density function $p(e)$ we transformed $\boldsymbol{\alpha}$ via
\begin{equation}
    \boldsymbol{\hat{\alpha}} = \boldsymbol{\alpha} - \ln\left({\Delta e \sum_{j=1}^J \exp(\alpha_j)}\right)
\label{eq:histogram_normalization}
\end{equation}
so that $\Delta e \sum_j{\exp(\hat\alpha_j)} = 1$. We used 25 bins, so each bin had a width $\Delta e = 0.04$.

We enforced smoothness in the histogram by applying a Gaussian Process (GP) prior on $\boldsymbol{\alpha}$ using a Mat\'ern-3/2 kernel. The covariance function of this kernel is
\begin{equation}
    \kappa(e) = s^2\left(1 + \frac{\sqrt{3}e}{\ell}\right)\exp\left(-\frac{\sqrt{3}e}{\ell}\right)
\label{eq:matern32}
\end{equation}
where $s$ sets the amplitude scale and $\ell$ sets the correlation length.

We adopted a penalized-complexity prior on the GP amplitude $s \sim \mathrm{Exponential}(\lambda_s = 0.6)$, which favors a uniform $p(e)$ and lets the data pull away from it \citep{Simpson2014}. We also adopted a penalized-complexity prior on the GP length scale, $(2\ell)^{-1/2} \sim \mathrm{Exponential}(\lambda_\ell = 1.0)$, which favors a smooth $p(e)$, and gives a probability of $p(\ell < 0.1) = 0.1$ \citep{Fuglstad2015}. Because $s$ and $\ell$ are strongly covariant, the GP can sometimes overfit with very short $\ell$ and very large $s$, which produces unphysically sharp ``spikes'' in $p(e)$. For a Mat\'ern-3/2 kernel, the derivative has variance $3s^2/\ell^2$, so $g = \sqrt{3}s/\ell$ is the root-mean-square slope of the logarithmic bin heights. Thus, to penalize extreme bin-to-bin variations, we multiplied the prior by $\exp(-0.1 g)$. In practice, this penalty disfavors histograms in which neighboring bins differ by more than a factor of ${\sim}3$, while having little effect on the broad, smooth features we aim to measure. We experimented and found that our results were not sensitive to exact choices of GP priors. 

We sampled from the posterior using \texttt{pymc} and a gradient-based Hamiltonian Monte Carlo using No U-Turn Sampling (NUTS) algorithm \citep{HoffmanGelman2011, Betancourt2013}. For each run, we checked convergence with the Gelman-Rubin statistic $\hat{R} < 1.01$ \citep{GelmanRubin1992} and required an effective sample size $\rm ESS \geq 500$.

\begin{figure}
    \centering
    \includegraphics[width=\columnwidth]{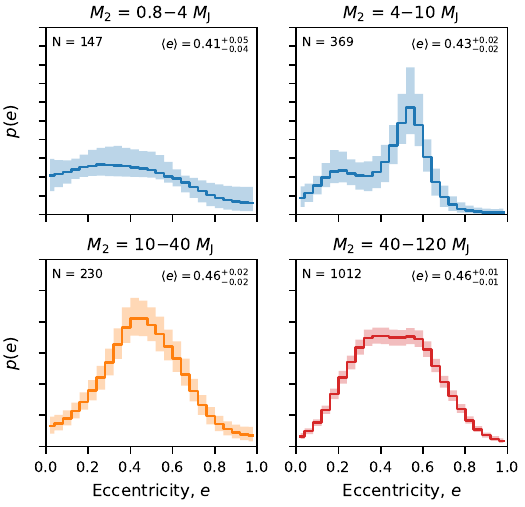}
    \caption{Results of 1D hierarchical histogram fits over four mass ranges: $0.8 - 4~\Mjup$ (top left), $4-10~\Mjup$ (top right), $10-40~\Mjup$ (bottom left), and $40-120~\Mjup$ (bottom right). Colors indicate object class: blue (planets), orange (brown dwarf desert), red (BD+LMS). Mean eccentricity $\e$ increases with companion mass $M_2$. The distributions for the largest planets $M_2 = 4-10~\Mjup$, brown dwarfs, and BD+LMS are well defined, but the distribution for the smallest planets ($M_2 = 0.8 - 4~\Mjup$) is broad, a reflection of the limits of the data, rather than an intrinsically broad $p(e)$. A desire to more finely resolve the shape of $p(e)$ as a function of $M_2$ motivates the development of a 2D model over the full $p(e,M_2)$ plane.}
    \label{fig:p(e)_1d_histogram}
\end{figure}

To characterize how $p(e)$ changes as a function of $M_2$, we split the Gaia Gold sample into four broad bins in $M_2$. Two bins corresponded to giant planets ($0.8{-}4~\Mjup$ and $4{-}10~\Mjup$), one bin corresponded to the brown dwarf desert ($10{-}40~\Mjup$), and one bin corresponded to BD+LMS ($40{-}120~\Mjup$). Results are shown in Figure \ref{fig:p(e)_1d_histogram}.

For the smaller planet bin ($0.8{-}4~\Mjup$), we measure mean eccentricity $\e = 0.41^{+0.05}_{-0.04}$ and a broad distribution. We interpret this broad distribution in this regime as reflecting the limited influence of the low number of objects and weakly constrained eccentricities over the flat prior, rather than an intrinsically broad distribution. Between $M_2 = 2{-}4~\Mjup$, we measure $\e = 0.43 \pm 0.02$, with a prominent mode near $e \sim 0.55$ and hints of a second mode (or shoulder) near $e \sim 0.2$. For objects in the brown dwarf desert, the distribution is Gaussian-like, with $\e = 0.46 \pm 0.02$. Finally, the LMS+BD exhibits a flat-topped distribution with high posterior probability between $0.3 \lesssim e \lesssim 0.7$, $\e = 0.46 \pm 0.01$, and almost no posterior probability mass at $e \approx 0$ or $e \approx 1$.

\subsection{2D hierarchical model} \label{subsec:2d_model}

To model the full relationship between $e$ and $M_2$, we extended the 1D hierarchical model of \S\ref{subsec:1d_model} to a 2D hierarchical model of the conditional distribution $p(e|M_2)$. Ideally, we would have modeled the joint distribution $p(e,M_2)$ directly. However, two realities precluded this approach. First, we have limited knowledge of both the intrinsic mass function and the Gaia selection function. Second, the range and rate of change of probability densities along the $e$ and $M_2$ axes are not the same, so a joint regularization risks smoothing the structure too much or too little. Modeling the conditional distribution $p(e|M_2)$ largely avoided these issues while still providing a robust marginalized $p(e)$ at every $M_2$. Thus, we chose to model the conditional distribution and convert to the joint distribution post-hoc, i.e. $p(e,M_2) = p(e|M_2) p(M_2)$. The uncertainties on per-object $M_2$ are in general small compared to uncertainties on per-object $e$, so the information lost by discarding the full convolution is minimal.

The likelihood function for the conditional distribution $p(e|M_2)$ is
\begin{equation}
\ln \mathcal{L}(\boldsymbol{\alpha}) = \sum_{n=1}^{N}
\ln\left[
    \frac{1}{D_n}
    \frac{1}{K}
    \sum_{k=1}^{K}
    \frac{p(e_{nk}\,|\,M_{2,nk};\boldsymbol{\alpha})}{p_0(e_{nk})}
\right],
\label{eq:2D_likelihood}
\end{equation}
where all quantities are the same as in the 1D likelihood (Eq. \ref{eq:1D_likelihood}), except that the 2D likelihood (Eq. \ref{eq:2D_likelihood}) includes samples of mass $M_{2,nk}$. Because each $\{M_2,e\}_{nk}$ pair is drawn jointly from the individual object orbit fit posteriors, covariances between the two quantities are preserved and the uncertainty in $M_2$ is propagated into the population model.

We described $p(e\,|\,M_2;\boldsymbol{\alpha})$ as a 2D regularized histogram, i.e., a set of 1D histograms in $e$, one for each mass bin. For $I$ bins in $M_2$ and $J$ bins in $e$, we define $x \equiv \log_{10}M_2$, and the function is
\begin{equation}
\begin{split}
p(e\,|\,x;\boldsymbol{\alpha}) &= \exp(\alpha_{ij}) \\
&\quad \text{for } x_i < x \leq x_{i+1} \text{ and } e_j < e \leq e_{j+1}
\end{split}
\label{eq:2D_histogram}
\end{equation}
where $\{x_i\}$ are the edges of the equal width mass bins (uniform $\Delta x$, log-uniform $\Delta M_2$), and $\{e_j\}$ define the edges of the eccentricity bins. The sensitivity correction $D_n$ averages the sensitivity over $p(e|M_2)$ at the $M_2$ of each sample Equation \ref{eq:detection_weight}. We normalized each mass bin separately following Equation \ref{eq:histogram_normalization}, so that each $p(e|M_2)$ mass bin was a valid probability distribution.

We used $J = 50$ eccentricity bins of uniform width $\Delta e_j = 0.02$ and $I = 50$ mass bins with approximately log-uniform widths over $M_2 = 0.8-160~\Mjup$. We shifted the $M_2$ bins away from exactly log-uniform so that a bin edge fell exactly at our nominal center for the brown dwarf desert ($M_2 = 23~\Mjup$); this requirement gave 32 log-uniform bins below $23~\Mjup$ and 18 above (0.046 and 0.047 dex, respectively). We set the upper limit of the mass range at $M_2$ = $160~\Mjup$ rather than $M_2 = 120~\Mjup$ (the Gaia DR4 team's cutoff for the Gold sample) because our astrometric orbit fitting produced several targets with sufficient posterior probability above $M_2 > 120~\Mjup$ such that censoring the data would have introduced biases into model fitting. We report population constraints only over the range $M_2 = 0.8-120~\Mjup$, where inference is both robust and scientifically meaningful.

We enforced smoothness along both $e$ and $M_2$ with a GP prior on $\boldsymbol{\alpha}$, constructed from the Mat\'ern-3/2 kernel $\kappa$ (Eq.~\ref{eq:matern32}) in each dimension. GP likelihood evaluation cost in general scales as $\mathcal{O}(N^3)$, the number of GP points, here $N = IJ = 2500$. Fortunately, by exploiting the structure inherent to our data, we were able to describe the covariance using two separable 1D kernels, so that the full $IJ \times IJ$ covariance matrix need never be formed \citep{Saatci2012}. Consequently, the computational cost of the GP evaluation was reduced from $\mathcal{O}(N^3)$ to $\mathcal{O}\big(IJ(I+J)\big)$, a speedup of several orders of magnitude.

The covariance of a separable GP in two dimensions is
\begin{equation}
s^2\,\kappa_x(x_i - x_{i'})\,\kappa_e(e_j - e_{j'}).
\label{eq:separable_gp}
\end{equation}
For this model, the GP hyper-parameters are amplitude $s$, length scale for eccentricity $\ell_e$, and length scale for log-mass $\ell_x$. We expect on astrophysical grounds and from our preliminary analysis in \S \ref{subsec:simple_model} that the giant planet and BD+LMS $p(e)$ distributions may differ in both shape and the scales on which they vary. We therefore allowed each of the three GP hyper-parameters $\theta =\{s, \ell_e, \ell_x\}$ to take separate values $\theta_{\rm lo}$ and $\theta_{\rm hi}$ below and above the brown dwarf desert, respectively. We enforced smoothness across this transition by modeling the logarithmic bin heights $\boldsymbol{\alpha}$ as two independent GPs, $\boldsymbol{\alpha}_{\rm lo}$ and $\boldsymbol{\alpha}_{\rm hi}$, joined by a logistic sigmoid in $x$, weighted by variance, i.e.,
\begin{equation}
    \boldsymbol{\alpha}(x) = \sqrt{1-w_x}\,\boldsymbol{\alpha}_{\rm lo}(x) + \sqrt{w_x}\,\boldsymbol{\alpha}_{\rm hi}(x)
\end{equation}
where,
\begin{equation}
    w_x = \frac{1}{1 + \exp\left[-(x - x_t)/\delta_t\right]}.
\end{equation}
The transition location $x_t $ was held fixed at the nominal center of the brown dwarf desert ($M_2 = 23~\Mjup$) and the transition width was held fixed at $\delta_t = 0.05$ dex. These values of $x_t$ and $\delta_t$ were chosen such that the component weights changed by $99\%$ between $10-40~\Mjup$.

The GP prior on the logarithmic bin heights of each component, $\boldsymbol{\alpha}_{\rm lo}$ and $\boldsymbol{\alpha}_{\rm hi}$, has the separable covariance of Eq. \ref{eq:separable_gp}, with hyper-parameters $\theta_{\rm lo}$ and $\theta_{\rm hi}$, respectively.

We assigned the amplitude and eccentricity length scales the same penalized-complexity priors as in the 1D model: $s \sim \mathrm{Exponential}(\lambda_s = 0.6)$ and $(2\ell)^{-1/2} \sim \mathrm{Exponential}(\lambda_\ell = 1.0)$. For the log-mass length scales, we adopted a log-normal prior that places 1\% probability below 0.2 dex, which would give ${\sim}68\%$ de-correlation over a factor of two change in $M_2$, and $1\%$ above 1 dex, beyond which we do not expect $p(e|M_2)$ to be correlated. Priors were identical for $\theta_{\rm lo}$ and $\theta_{\rm hi}$, meaning we allowed the data to determine whether different eccentricity structure could be identified across the brown dwarf desert in $p(e|M_2)$. Unlike the 1D model, we did not apply a penalty on the slope of the logarithmic bin heights.

As for the 1D model, we sampled from the posterior using \texttt{pymc} and a gradient-based Hamiltonian Monte Carlo using No U-Turn Sampling (NUTS) algorithm \citep{HoffmanGelman2011, Betancourt2013}. For each run, we checked convergence with the Gelman-Rubin statistic $\hat{R} < 1.01$ \citep{GelmanRubin1992} and required an effective sample size $\rm ESS \geq 500$.

To convert $p(e|M_2)$ to the joint distribution $p(e,M_2) = p(e|M_2) p(M_2)$, we estimated the mass function $p(M_2)$ by summing the $M_2$ posterior samples of all targets in each mass bin, and dividing by the survey completeness $C(M_2)$. Note that this completeness correction alters our reported joint distribution $p(e,M_2)$, but has no influence on the conditional distribution $p(e|M_2)$, which is the space in which we fit the data. For this study, we are most interested in the relative differences in $p(e)$ as a function of $M_2$, which is only weakly dependent on $C(M_2)$. We stress that our results should not be interpreted as absolute occurrence rates. A full accounting of completeness is beyond the scope of our analysis.

We calculated $C(M_2)$ as the fraction of companions of mass $M_2$ that would be detected around the stars of the gold parent sample, averaged over periods log-uniform in $P = 300$--$3000$\,d and over eccentricities drawn from our fitted $p(e|M_2)$, using the approximate detection limit of \citetalias{Segransan2026}  (\citeyear{Segransan2026}) for circular orbits, which we modify to account for decreased detection sensitivity for eccentric orbits, 
\begin{equation}
    P_{\rm det}(S, P, e) = \frac{P_{\rm gold}(S, e)}{P_{\rm gold}(S, 0)}\,\Phi\left[S - T(P)\right],
\end{equation}
where $P_{\rm gold}(S, e)/P_{\rm gold}(S, 0)$ is the sensitivity to an orbit of eccentricity $e$ relative to a circular orbit, from our sensitivity map (Eq. \ref{eq:detection_weight}), $\Phi$ is the standard normal cumulative distribution, $S$ is the signal-to-noise ratio of the companion, and $T(P)$ is the period-dependent detection threshold of \citetalias{Segransan2026}  (\citeyear{Segransan2026}). Below $M_2 = 2.8~\Mjup$, where $C(M_2) < 0.2$, we held $p(M_2)$ fixed at its value at $2.8~\Mjup$, rather than amplify sampling noise in low completeness regions. 

The results of our 2D hierarchical model are shown in Figure \ref{fig:p(e,M2)}. Several features are immediately apparent. At high companion mass, the BD+LMS population forms a single, broad distribution in $p(e,M_2)$. Below the sparsely populated brown dwarf desert, the broad class of planets appears to be separated into two overlapping clusters: giant planets ($e \lesssim 0.4$) and super-giant planets ($e \gtrsim 0.4$). The Super-giant planets extend into the brown dwarf desert, whereas giant planets reach masses no higher than ${\sim}8~\Mjup$. From the marginalized $p(e)$ distributions as a function of $M_2$ (top row of small panels in Figure \ref{fig:p(e,M2)}), it appears that any bimodality in the $p(e,M_2)$ plane fades away by the middle of the brown dwarf desert. In \S\ref{sec:model_comparison} we investigate the statistical significance of this bimodality.

\begin{figure*}
    \centering
    \includegraphics[width=\textwidth]{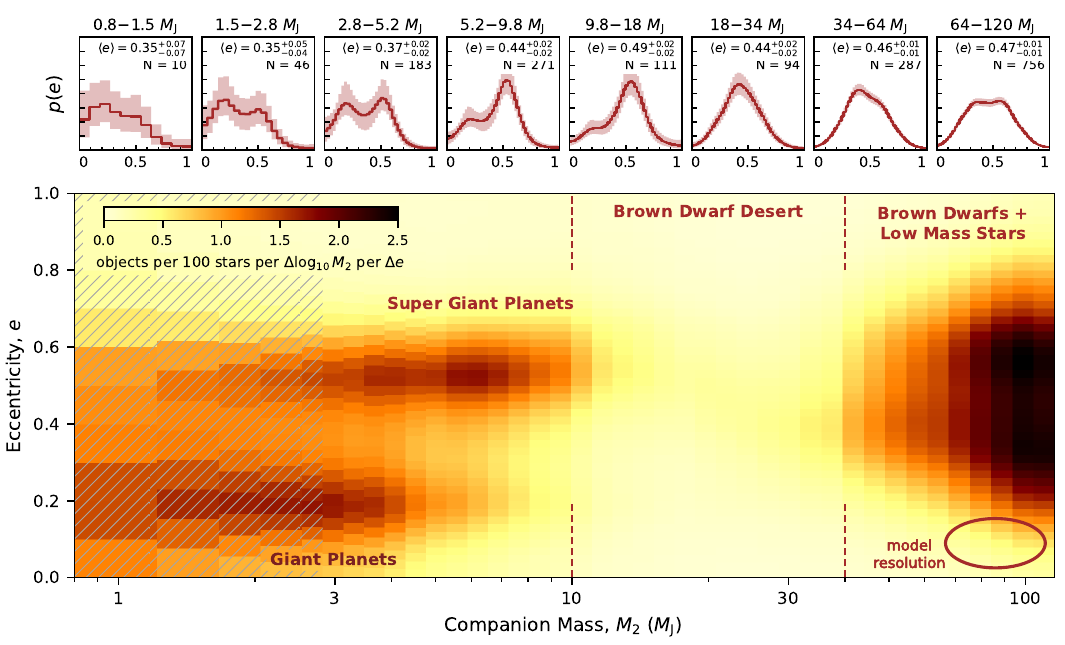}
    \caption{Joint probability distribution $p(e,M_2)$ for the Gaia DR4 Gold sample, as inferred from our 2D hierarchical model. Main panel: probability density $p(e,M_2)$. Dark regions denote high probability density, and light regions denote low probability density. The hatching below $2.8~\Mjup$ indicates the low completeness region, i.e. $C(M_2) < 20\%$. For visualization purposes, below $M_2 = 5.2~\Mjup$, where object counts are low, we apply Voronoi binning \citep{Cappellari2003}, re-interpolated onto a rectangular grid. Above the brown dwarf desert, the broad eccentricity distribution of BD+LMS is clearly visible. The ellipse in the bottom right corner indicates the FWHM resolution of our model. Below the desert, planets appear to be separated into two groups: giant planets ($e \lesssim 0.4$), and super-giant planets ($e \gtrsim 0.4$). The super-giant planets extend into the brown dwarf desert, whereas giant planets reach masses no higher than ${\sim}8~\Mjup$. Top row: 1D-marginalized slices of eccentricity $p(e)$, in log-uniform bins of $M_2$. Mean eccentricity $\e$ rises steadily from $\e = 0.35$ at $M_2 = 0.8~\Mjup$ to $e \approx 0.45$ at the lower edge of the brown dwarf desert; $\e$ is mostly constant across the desert and into the BD+LMS mass regime. At lowest $M_2$, $p(e)$ has a mode near $e \sim 0.2$, with a second mode emerging at $e \sim 0.55$ as $M_2$ increases toward the brown dwarf desert. Within the desert, the distribution is unimodal, becoming broader and more flat-topped for BD+LMS.}
    \label{fig:p(e,M2)}
\end{figure*}

\begin{figure*}
    \centering
    \includegraphics[width=\textwidth]{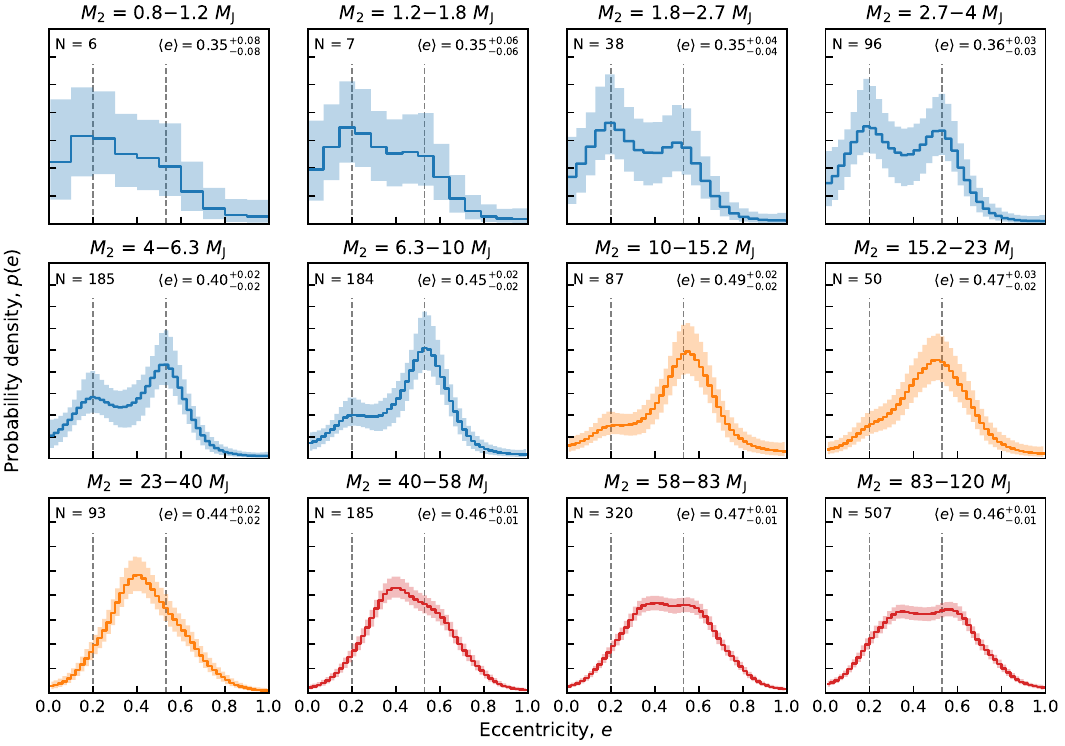}
    \caption{1D slices of $p(e)$, taken from our 2D hierarchical fit for $p(e,M_2)$. The solid line shows the median $p(e)$ model, and shaded regions indicate the 16th-84th posterior interval. Objects are grouped in approximately log-uniform bins in $M_2$, with bin edges adjusted slightly to align with our nominal groupings, matching Figure \ref{fig:p(e)_1d_histogram}. Colors indicate nominal object class: planets (blue), brown dwarf desert (orange), or BD+LMS (red). In the top row, histograms are plotted at lower resolution, with $\Delta e$ bin sizes derived from rectangularized Voronoi binning, as in Figure \ref{fig:p(e,M2)}. Dashed vertical lines are drawn at $e=0.2$ and $e=0.53$ to guide the eye to the location of the two modes in the planet population. While the mean eccentricity rises steadily from $M_2 = 0.8~\Mjup$ to $15~\Mjup$, the location of the modes remains largely invariant. The transition from a planet-like distribution in the lower-mass half of the brown dwarf desert ($M_2 < 23~\Mjup$) to a more star-like distribution in the higher-mass half ($M_2 > 23~\Mjup$) is smooth, which may indicate an overlap between the upper tail of the planetary mass function and the lower tail of the stellar mass function.}
    \label{fig:p(e)_slices_from_2d_fits}
\end{figure*}

Figure \ref{fig:p(e)_slices_from_2d_fits} shows 1D slices $p(e)$ taken from the 2D $p(e,M_2)$ plane, plotted to illustrate how the shape of the eccentricity distribution varies smoothly as a function of companion mass. For the smallest giant planets ($M_2 = 0.8-1.2~\Mjup$) we found $\e = 0.35 \pm 0.08$, a mode at $e \approx 0.2$, and a Rayleigh-like shape. As mass increases, a second peak at $e \approx 0.53$ gains prominence, and the mean eccentricity rises to $\e = 0.49 \pm 0.02$ at $M_2 = 15~\Mjup$. The eccentricity distribution in the high mass portion of the brown dwarf desert ($M_2 = 23-40~\Mjup$) exhibits a peak near $e\approx 0.4$, and a shape that steadily relaxes toward the BD+LMS $p(e)$ morphology above $M_2 = 58~\Mjup$. At this point, the distribution becomes flat-topped.

To test whether the smooth change in the eccentricity distribution across the brown dwarf desert was imposed by the GP covariance in our model, we refit three desert bins ($M_2 = 10{-}15, 15{-}23, 23{-}40\,\Mjup$) using independent 1D histogram models, finding the same qualitative behavior, albeit at lower resolution and with posterior distributions closer to the flat prior (as expected, given the relatively low number of objects in the brown dwarf desert). We conclude that the transition from planet-like $p(e)$ morphology on the low-mass end of the brown dwarf desert to binary-like $p(e)$ morphology on the high-mass end is real, and not an artifact of our data model. Thus, the shape of the eccentricity distribution appears to support the idea that the brown dwarf desert represents the overlap region between the upper tail of the planetary mass function and the lower tail of the stellar mass function.

Giant planet and brown dwarf formation is expected to depend on companion-to-star mass ratio $q = M_2/M_1$ as much as on absolute companion mass $M_2$. So, we repeated our hierarchical analysis to determine $p(e,q)$. Our procedure was identical, except that $q$ replaces $M_2$ in the analysis. Results are shown in Figure \ref{fig:p(e,q)}. Due to the limited stellar mass range of the Gaia Gold sample (95\% interval $M_1 = 0.59 - 1.01 \Msun$), there is little difference between $p(e,M_2)$ versus $p(e,q)$.

\begin{figure*}
    \centering
    \includegraphics[width=\textwidth]{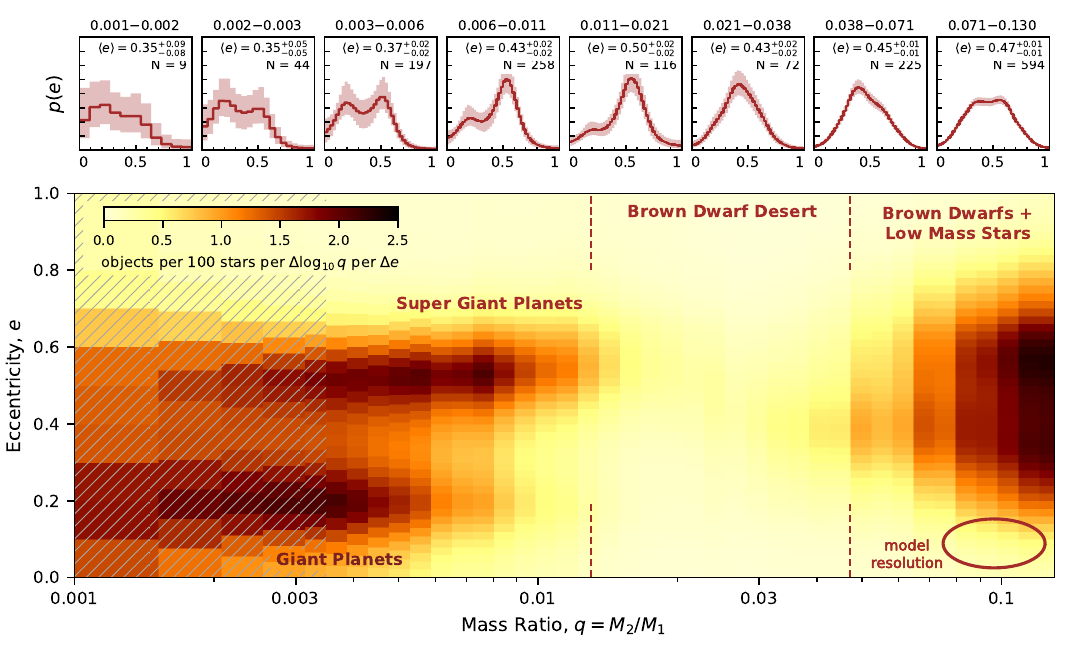}
    \caption{Joint probability distribution $p(e,q)$, for the Gaia DR4 Gold sample, as inferred from our 2D hierarchical model. This figure is identical to Figure \ref{fig:p(e,M2)}, except that this figure plots results for a hierarchical model fit to mass ratio $q = M_2/M_1$ rather than absolute companion mass $M_2$. Due to the limited stellar mass range of the Gaia Gold sample (95\% interval $M_1 = 0.59{-}1.01 \Msun$), there is little difference between $p(e,M_2)$ versus $p(e,q)$.}
    \label{fig:p(e,q)}
\end{figure*}

\begin{figure*}
    \centering
    \includegraphics[width=\textwidth]{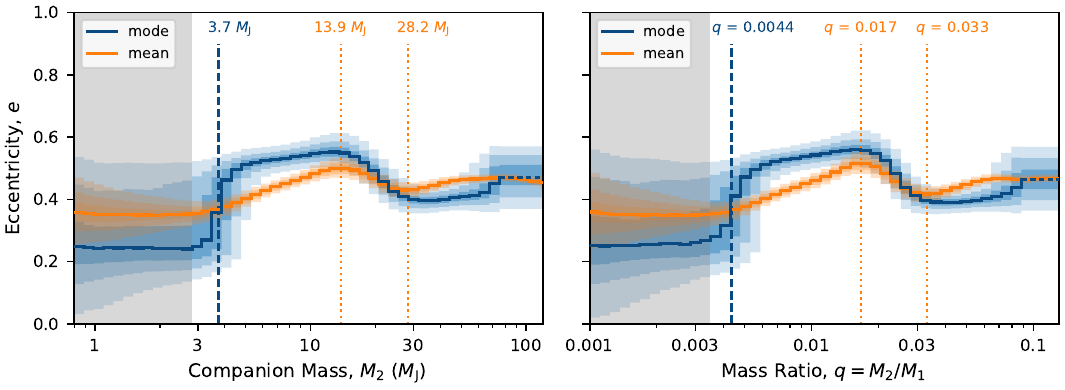}
    \caption{Mean (orange) and mode (blue) of the conditional eccentricity distribution $p(e|M_2)$, as a function of $M_2$ (left) and $q = M_2/M_1$ (right). Values were calculated from our hierarchical 2D histogram model. Solid lines show the median-of-mean and median-of-mode, with shaded regions indicating the 25th, 50th, and 75th percentile confidence intervals. Below $2.8~\Mjup$, the grey shaded region indicates low completeness, $C < 20\%$. Above $M_2 \sim 75~\Mjup$ ($q \sim 0.088$), a weak bimodality in $p(e)$ emerges, making computation of the mode unstable; we plot mode as a flat dotted line in this region. The dashed vertical blue line marks the switch in the mode curve, where the $e \approx 0.53$ mode becomes more pronounced than the $e \approx 0.2$ mode. The switch at $q = 0.0044$ is close to the mass ratio of $q \approx 0.003$ above which a planet makes its disk eccentric, suggesting that the transition from the low-eccentricity mode to the high-eccentricity mode may be related to planet--disk interactions.  The dotted orange lines indicate the local minimum/maximum of the mean curve. The local min/max at $13.9~\Mjup$ and $28.2~\Mjup$ provide a dynamical definition for the brown dwarf desert, which roughly agrees with definitions based on companion occurrence rate and on host star metallicity.} 
    \label{fig:mean_mode_e}
\end{figure*}

Figure \ref{fig:mean_mode_e} shows the mean eccentricity $\e$ and the mode of $p(e)$ as a function of $M_2$ and $q$, derived from our hierarchical analysis. We also present these values in Tables \ref{tab:ecc_m2} and \ref{tab:ecc_q}. Whereas the mean eccentricity increases steadily from $0.8{-}10~\Mjup$, the mode of the distribution switches from $e \approx 0.2$ to $e \approx 0.53$ at $M_2 \sim 3.7~\Mjup$, or $q \sim 0.0044$. This value is close to the mass ratio of $q \approx 0.003$ above which a planet makes its disk eccentric \citep{kley2006, Teyssandier2017}, suggesting that the transition may be related to planet--disk interactions; we discuss this point further in \S\ref{sec:discussion}. The mean and mode of the eccentricity distribution both have a local minimum and maximum near ${\sim}14~\Mjup$ and ${\sim}28~\Mjup$. These local extrema are quite close to the brown dwarf desert boundaries of $15-35~\Mjup$ identified by \citepalias{Segransan2026} from the occurrence rate and metallicity distribution of the Gaia Gold sample.

\begin{deluxetable*}{lcccccccc}
\tablecaption{Mean and mode eccentricities as a function of companion mass $M_2$ \label{tab:ecc_m2}}\tablehead{
\colhead{$M_2$} & \multicolumn{4}{c}{Mean $e$} & \multicolumn{4}{c}{Mode $e$} \\
\cline{2-5} \cline{6-9}
\colhead{($\Mjup$)} & \colhead{Median} & \colhead{25\%} & \colhead{50\%} & \colhead{75\%} & \colhead{Median} & \colhead{25\%} & \colhead{50\%} & \colhead{75\%}
}
\startdata
0.80--0.89 & 0.360 & 0.330--0.390 & 0.299--0.422 & 0.257--0.472 & 0.246 & 0.189--0.327 & 0.140--0.438 & 0.036--0.541 \\
0.89--0.99 & 0.356 & 0.328--0.384 & 0.300--0.415 & 0.259--0.460 & 0.240 & 0.189--0.313 & 0.142--0.427 & 0.043--0.529 \\
0.99--1.10 & 0.354 & 0.329--0.380 & 0.301--0.409 & 0.265--0.450 & 0.238 & 0.189--0.309 & 0.145--0.424 & 0.050--0.524 \\
1.10--1.22 & 0.352 & 0.329--0.376 & 0.303--0.404 & 0.269--0.440 & 0.243 & 0.193--0.311 & 0.151--0.423 & 0.060--0.517 \\
1.22--1.35 & 0.351 & 0.330--0.374 & 0.307--0.399 & 0.276--0.433 & 0.243 & 0.197--0.309 & 0.157--0.420 & 0.073--0.515 \\
1.35--1.50 & 0.351 & 0.331--0.371 & 0.309--0.395 & 0.281--0.427 & 0.244 & 0.201--0.314 & 0.163--0.428 & 0.088--0.516 \\
1.50--1.67 & 0.350 & 0.332--0.370 & 0.312--0.391 & 0.285--0.421 & 0.245 & 0.203--0.314 & 0.168--0.427 & 0.100--0.515 \\
1.67--1.85 & 0.351 & 0.334--0.368 & 0.315--0.387 & 0.290--0.415 & 0.245 & 0.204--0.317 & 0.171--0.432 & 0.111--0.516 \\
1.85--2.06 & 0.351 & 0.335--0.366 & 0.319--0.384 & 0.294--0.410 & 0.241 & 0.202--0.308 & 0.173--0.430 & 0.119--0.514 \\
2.06--2.29 & 0.351 & 0.337--0.366 & 0.321--0.383 & 0.299--0.405 & 0.244 & 0.206--0.315 & 0.177--0.446 & 0.132--0.517
\enddata
\tablecomments{The mean and mode of $p(e|M_2)$ from the 2D histogram fit: the median and the central 25\%, 50\%, and 75\% intervals over the posterior draws. Above $M_2 = 75.3\,\Mjup$, $p(e|M_2)$ has two peaks of about equal height; the mode is held fixed at the value where the median mode and the median mean cross. The full table is available in machine-readable format. A portion is shown here for guidance regarding its form and content.}\end{deluxetable*}

\begin{deluxetable*}{lcccccccc}
\tablecaption{Mean and mode eccentricities as a function of mass ratio $q = M_2/M_1$ \label{tab:ecc_q}}
\tablehead{
\colhead{$q$} & \multicolumn{4}{c}{Mean $e$} & \multicolumn{4}{c}{Mode $e$} \\
\cline{2-5} \cline{6-9}
\colhead{} & \colhead{Median} & \colhead{25\%} & \colhead{50\%} & \colhead{75\%} & \colhead{Median} & \colhead{25\%} & \colhead{50\%} & \colhead{75\%}
}
\startdata
0.0010--0.0011 & 0.362 & 0.328--0.396 & 0.292--0.432 & 0.245--0.487 & 0.252 & 0.191--0.355 & 0.133--0.468 & 0.025--0.558 \\
0.0011--0.0012 & 0.357 & 0.327--0.389 & 0.294--0.423 & 0.252--0.472 & 0.249 & 0.192--0.342 & 0.135--0.456 & 0.034--0.541 \\
0.0012--0.0014 & 0.354 & 0.326--0.383 & 0.297--0.415 & 0.257--0.460 & 0.248 & 0.195--0.336 & 0.141--0.452 & 0.045--0.532 \\
0.0014--0.0015 & 0.352 & 0.327--0.378 & 0.300--0.408 & 0.264--0.449 & 0.249 & 0.199--0.329 & 0.148--0.447 & 0.058--0.528 \\
0.0015--0.0017 & 0.352 & 0.329--0.375 & 0.305--0.404 & 0.272--0.440 & 0.253 & 0.204--0.333 & 0.156--0.452 & 0.074--0.529 \\
0.0017--0.0019 & 0.352 & 0.330--0.373 & 0.307--0.399 & 0.279--0.434 & 0.256 & 0.206--0.339 & 0.161--0.457 & 0.091--0.527 \\
0.0019--0.0021 & 0.351 & 0.332--0.371 & 0.311--0.395 & 0.283--0.424 & 0.259 & 0.209--0.342 & 0.168--0.456 & 0.104--0.524 \\
0.0021--0.0023 & 0.350 & 0.333--0.369 & 0.313--0.389 & 0.288--0.416 & 0.257 & 0.209--0.341 & 0.171--0.455 & 0.113--0.522 \\
0.0023--0.0026 & 0.350 & 0.334--0.366 & 0.318--0.383 & 0.293--0.408 & 0.258 & 0.212--0.346 & 0.175--0.457 & 0.123--0.518 \\
0.0026--0.0028 & 0.349 & 0.336--0.363 & 0.320--0.379 & 0.299--0.401 & 0.253 & 0.211--0.340 & 0.177--0.454 & 0.131--0.515
\enddata
\tablecomments{The mean and mode of $p(e|q)$ from the 2D histogram fit: the median and the central 25\%, 50\%, and 75\% intervals over the posterior draws. Above $q = 0.088$, $p(e|q)$ has two peaks of about equal height; the mode is held fixed at the value where the median mode and the median mean cross. The full table is available in machine-readable format. A portion is shown here for guidance regarding its form and content.}
\end{deluxetable*}

\section{Model Comparison} \label{sec:model_comparison}

Our hierarchical analysis of the $p(e,M_2)$ joint distribution revealed tentative evidence for a bifurcation of planetary-mass companions to GK stars into a low-mass, low-eccentricity cluster and a high-mass, high-eccentricity cluster. To assess the statistical significance of this bifurcation, we fit a suite of different models in 1D and 2D and compared the statistical evidence for or against each model. These models were chosen to determine whether the data prefer models with one or multiple components.

For the model comparisons below, we considered objects in the mass range $M_2 = 0.8 - 23~\Mjup$, i.e., planetary-mass object up to our nominal middle of the brown dwarf desert. We experimented with different mass ranges and found that our conclusions were not sensitive to the exact choice of mass limits. We choose to report values for the widest reasonable mass range for giant planets + super-giants because this is the range we defined \textit{a priori} from metallicity and occurrence arguments in \citetalias{Segransan2026}  (\citeyear{Segransan2026}), rather than \textit{post hoc} from our own eccentricity analysis. Thus, these limits do not double-condition the data or bias our inferences.

\subsection{1D model comparison} 

To determine whether a one-component or two-component model is preferred, we fit a suite of 1D parametric models to the planetary-mass population. Our parametric model suite consisted of three single-component distributions (Beta, Rayleigh, Half-Gaussian) plus two mixture distributions (Rayleigh + Gaussian, Beta + Beta) consisting of two components each.

We fit each parametric model using the hierarchical 1D model described in \S \ref{subsec:1d_model}, replacing the likelihood function $p(e_{nk};\boldsymbol{\alpha})$ of Eq.\ \ref{eq:1D_likelihood} with the appropriate parametric form,
\begin{align}
   f_{\rm B}(e;a,b) &= \frac{\Gamma(a+b)e^{a-1}(1-e)^{b-1}}{\Gamma(a)\Gamma(b)}, \\
   f_{\rm R}(e;\sigma) &= \frac{e}{\sigma^2}\exp\left(-e^2/2\sigma^2\right), \\
   f_{\rm G}(e;\mu,\sigma) &= \frac{\sqrt{2}}{\sigma\sqrt{\pi}}\exp\left(-(e-\mu)^2/2\sigma^2\right),
\end{align}

Models were truncated to the range [0,1], and priors on distribution hyper-parameters were chosen to be broad and uninformative (see Table \ref{tab:waic_1d_priors}). As before, we sampled from the posterior using Hamiltonian Monte Carlo and the No U-Turn Sampler \citep{HoffmanGelman2011, Betancourt2013, pymc2023}.

\begin{table}
\centering
\caption{Priors on the six 1D parametric models used to perform model comparison.}
\label{tab:waic_1d_priors}
\begin{tabular}{lll}
\hline
Model & Parameter & Prior \\
\hline
Half-Gaussian & $\ln \sigma$ & $\mathcal{N}(0, 5)$ \\
Rayleigh & $\ln \sigma$ & $\mathcal{N}(0, 5)$ \\
Beta & $\mu = a/(a + b)$ & $\mathcal{U}(0.01, 0.99)$ \\
 & $\tau = (a + b)^{-1/2}$ & $\mathcal{U}(0.01, 10)$ \\
\hline
Beta + Beta & $f_1$ & $\mathcal{U}(0, 1)$ \\
 & $\mu_1, \mu_2$ & $\mathcal{U}(0.01, 0.99)$ \\
 & $\tau_1, \tau_2$ & $\mathcal{U}(0.01, 10)$ \\
Rayleigh + Gaussian & $f_1$ & $\mathcal{U}(0, 1)$ \\
 & $\ln \sigma_1$ (Rayleigh) & $\mathcal{N}(0, 5)$ \\
 & $\mu_2$ (Gaussian) & $\mathcal{U}(0, 1)$ \\
 & $\ln \sigma_2$ (Gaussian) & $\mathcal{U}(\ln 0.01, 0)$ \\
\hline
\end{tabular}
\end{table}

\begin{figure*}
    \centering
    \includegraphics[width=\textwidth]{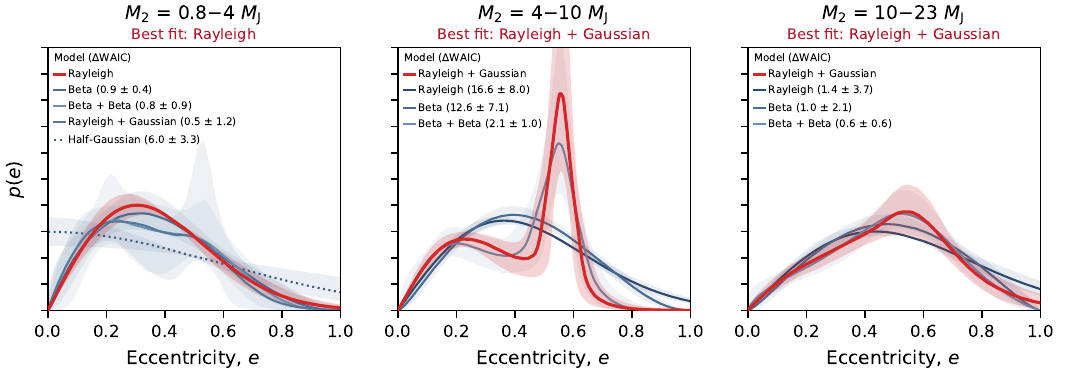}
    \caption{1D parametric eccentricity distribution $p(e)$ model fits across three mass ranges: $0.8-4~\Mjup$ (left), $4-10~\Mjup$ (middle), and $10-23~\Mjup$ (right). In each panel, the preferred model as determined by \dwaic is plotted in red; other models are plotted in blue. On the left panel, the moderately disfavored Half-Gaussian distribution is plotted as a dotted line, and on all other panels the Half-Gaussian is withheld, as it is strongly disfavored. In the low-mass (left) and high-mass bins (right), \dwaic does not provide strong differentiation between the other models. In the intermediate-mass bin (middle), the two-component models are favored.}
    \label{fig:compare_1d}
\end{figure*}

We fit each model across three mass ranges: $0.8{-}4~\Mjup$, $4{-}10~\Mjup$, and $10{-}23~\Mjup$. Results are shown in Figure \ref{fig:compare_1d}.

We compared models using the Widely Applicable Information Criterion \citep[WAIC;][]{Watanabe2010} and calculated uncertainty on \dwaic via Pareto smoothed importance sampling leave-one-out cross validation \citep[PSIS-LOO;][]{Gelman2013, Vehtari2015}. \dwaic values for each mass range, and for the full $M_2 = 0.8{-}23~\Mjup$ range, are listed in Table \ref{tab:delta_waic}.

In both the lowest mass bin ($M_2 = 0.8 - 4~\Mjup$) and the highest mass bin ($M_2 = 10-23~\Mjup$) all models performed equally well (\dwaic $\lesssim 2$), except for the Half-Gaussian distribution, which was modestly disfavored at low mass and strongly disfavored at high mass. In the middle mass bin, $M_2 = 4-10~\Mjup$, the two-component mixtures, Rayleigh + Gaussian and Beta + Beta, provided the best fit to the data; the single Beta and single Rayleigh distributions were modestly disfavored at $\sim2\sigma$, and the Half-Normal distribution was strongly disfavored at $\sim5\sigma$. Within this middle mass range, the Rayleigh and Gaussian components find modes at $e = 0.23 \pm 0.04$ and $e= 0.55 \pm 0.22$, matching the apparent low-$e$ and high-$e$ clusters evident in the $p(e,M_2)$ map (Figure \ref{fig:p(e,M2)}). Across the full mass range, the two-component models were once again favored, with modest evidence against the single Beta and single Rayleigh models and strong evidence against the Half-Normal distribution. We interpret these results as provisional, but not yet conclusive, evidence that giant planets and super-giant planets belong to distinct populations.

\begin{deluxetable*}{lcccc}
\tablecaption{Comparison of 1D parametric eccentricity distributions \label{tab:delta_waic}}
\tablehead{
\colhead{} & \multicolumn{4}{c}{\dwaic} \\
\cline{2-5}
\colhead{Model} & \colhead{$0.8$--$4\,\Mjup$} & \colhead{$4$--$10\,\Mjup$} &
\colhead{$10$--$23\,\Mjup$} & \colhead{$0.8$--$23\,\Mjup$}
}
\startdata
Half-Gaussian       & $6.0 \pm 3.3$ & $51.9 \pm 12.6$ & $19.7 \pm 9.3$ & $74.6 \pm 16.8$ \\
Rayleigh          & $\mathbf{0}$   & $16.6 \pm 8.0$  & $1.4 \pm 3.7$   & $16.8 \pm 9.1$  \\
Beta              & $0.9 \pm 0.4$  & $12.6 \pm 7.1$  & $1.0 \pm 2.1$   & $10.4 \pm 6.8$  \\
Rayleigh + Gaussian & $0.5 \pm 1.2$  & $\mathbf{0}$    & $\mathbf{0}$    & $\mathbf{0}$    \\
Beta + Beta       & $0.8 \pm 0.9$  & $2.1 \pm 1.0$   & $0.6 \pm 0.6$   & $1.4 \pm 1.1$   \\
\enddata
\tablecomments{\dwaic is relative to the best model in each $M_2$ range; lower values are better. Uncertainties are the standard errors of pointwise differences.}
\end{deluxetable*}

\subsection{2D model comparison}

We also compared two different parametric 2D models. Our first model was a ``Flexible Beta'' which described $p(e,M_2)$ as a Beta distribution $B(a,b)$, with parameters $a$ and $b$ allowed to vary smoothly as a function of $M_2$. In practice, we enforced this smoothness by placing a Mat\'ern-3/2 GP on the mean, $\mu$, and the inverse concentration, $\tau$.

Our second model was a three-component mixture model, which we label the ``RGB'' model after its three components: Rayleigh + Gaussian + Beta. These components were chosen to represent the Giant (Rayleigh), Super-Giant (Gaussian), and BD+LMS (Beta) populations, under the ansatz that the brown dwarf desert is where the tails of these populations overlap, rather than a distinct class of objects. The mixture weights were described by logistic sigmoid functions
\begin{align}
    w_B &= 1/\left(1 + \exp\left[-(x - x_B)/\delta_B\right]\right), \\
    w_R &= (1 - w_B)/\left(1 + \exp\left[-(x_R - x)/\delta_R\right]\right), \\
    w_G &= 1 - w_R - w_B,
\end{align}
where $x \equiv \log_{10} M_2$, $x_R$ and $x_B$ are the transition masses, and $\delta_R$ and $\delta_B$ are the transition widths. The asymptotic values of the mixture weights were fixed to zero and unity, i.e. $w_R = 1$ as $M_2 \rightarrow 0$, $w_R = 0$ as $M_2 \rightarrow \infty$, and vice versa for $w_B$. The Beta distribution shape was held fixed at values determined from a 1D fit for $p(e)$ over $M_2 = 40{-}120~\Mjup$, while the Rayleigh scale $\sigma_R$, Gaussian mean $\mu_G$ and Gaussian standard deviation $\sigma_G$ were free parameters. Priors for both models are given in Table \ref{tab:waic_2d_priors}.

\begin{table}
\centering
\caption{Priors on the two 2D parametric models used to perform model comparison. $s$ and $\ell$ are the GP amplitudes and length scales; $\ell$ and $\delta$ are in dex.}
\label{tab:waic_2d_priors}
\begin{tabular}{lll}
\hline
Model & Parameter & Prior \\
\hline
Flexible Beta & $\mu_0$ & $\mathcal{U}(0.01, 0.99)$ \\
 & $\tau_0$ & $\mathcal{U}(0.01, 10)$ \\
 & $s_\mu, s_\tau$ & $\mathrm{Exp}(0.60)$ \\
 & $\ln \ell_\mu, \ln \ell_\tau$ & $\mathcal{N}(\ln 0.447, 0.346)$ \\
\hline
RGB & $\ln \sigma_R$ & $\mathcal{U}(\ln 0.01, \ln 10)$ \\
 & $\mu_G$ & $\mathcal{U}(0, 1)$ \\
 & $\ln \sigma_G$ & $\mathcal{U}(\ln 0.01, 0)$ \\
 & $(a, b)$ & fixed, $(2.57, 2.97)$ \\
 & $\log_{10} M_B$ & $\mathcal{N}(\log_{10} 20, 0.129)$ \\
 & $\log_{10} M_R$ & $\mathcal{U}(\log_{10} 0.8, \log_{10} M_B)$ \\
 & $\ln \delta_R, \ln \delta_B$ & $\mathcal{N}(\ln 0.102, 0.346)$ \\
\hline
\end{tabular}
\end{table}

\begin{figure*}
    \centering
    \includegraphics[width=\textwidth]{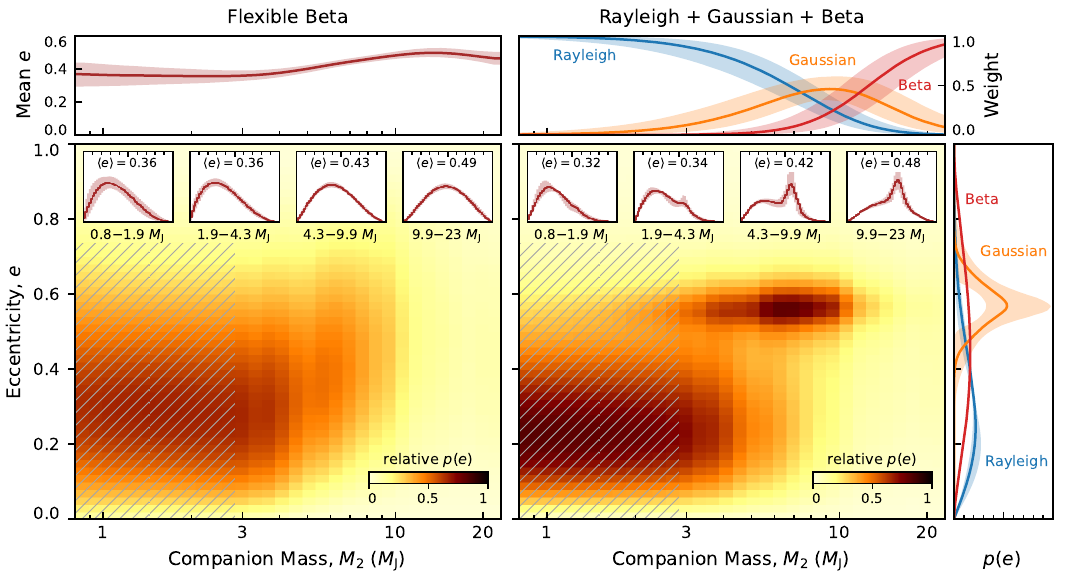}
    \caption{Results of a hierarchical Bayesian model fit using two parametric forms for the $p(e|M_2)$ likelihood over the range $M_2 = 0.8 - 23~\Mjup$. The large panels and their insets are drawn identically to Figure \ref{fig:p(e,M2)}. Left: the ``Flexible Beta'' model, wherein the beta distribution hyperparameters $\{\mu,\tau\}$ are allowed to vary smoothly as a function of $M_2$. Top left: mean eccentricity of the Flexible Beta model as a function of $M_2$. Right: a three-component mixture model consisting of a Rayleigh + Gaussian + Beta (``RGB''; see main text for details). Top right: mixture weights for the RGB model. Far right: individual components for the RGB model. The Flexible Beta model is by construction smooth and unimodal, whereas the RGB model is able to detect the Super-Giant peak at $e\sim0.55$. The RGB model is modestly preferred over the Flexible Beta model, with $\dwaic = 12.8 \pm 7.0$.}
    \label{fig:compare_2d}
\end{figure*}

The results of our 2D parametric model fits are shown in Figure \ref{fig:compare_2d}. After fitting the model using HMC + NUTS, we found $\dwaic = 12.5 \pm 7.0$ in favor of the three-component RGB model over the Flexible Beta model. As in the 1D case, the data prefer a model which allows for structure in the $p(e,M_2)$ plane, albeit at modest significance. 

\section{Discussion} \label{sec:discussion}

\subsection{Consideration of false positive scenarios}\label{subsec:discussion_fp_scenarios}

We considered the possibility that contamination from astrophysical false positives could be influencing our results. The most common false positive scenario in the Gaia DR4 planet candidate catalog is from near equal-mass binary stars with orbital periods of a few years.  Such objects induce photocenter motion that is indistinguishable from motion caused by a dark planetary-mass object \citep{marcussen2023}. In principle, significant contamination for planet candidates with masses $3{-}10~\Mjup$ could raise the mean eccentricity of this population, because eccentricities of stellar binaries tend to be higher than those of planets. However, the likelihood that the Gold sample could be contaminated by more than a few percent is very low. The Gold sample was selected using a $90\%$ threshold on the probability that the sub-stellar companion is dark, $P_{\rm dark}$, which effectively eliminates twin binaries based on the position of the source on the color-magnitude diagram given the measured luminosity, effective temperature, and metallicity \citepalias{Segransan2026}. More generally, there is no \textit{a priori} expectation that the false positive rate should change sharply at low $M_2$, given the smooth change in planet occurrence rate as a function of $M_2$ \citep[e.g.,][]{vanzandt2026}. Furthermore, we did not find evidence of a threshold relationship between $M_2$ or $e$ and $P_{\rm dark}$ in the actual data.

Next, we considered the possibility that super-giant planet candidates differ from the other systems in the Gold sample in some way other than mass or eccentricity. If a strong correlation does exist, it could hint at a different, lesser-known form of false positive. We compared the distributions of stellar mass, orbital period, and orbital inclination for the super-giants with planet candidates with masses. Kolmogorov-Smirnov tests of the different distributions found that super-giants tend to orbit slightly more massive stars, have longer orbital periods, and have slightly more edge-on orbits than less massive giant planets, but with a statistical significance of $< 3 \sigma$. These differences are consistent with observed trends in giant planet occurrence rates \citep{Fulton2021, vanzandt2026} and known astrometric detection biases and are not suggestive of an increase in false positive rate significant enough to produce the observed eccentricity distribution.

Another possible source of contamination is pairs of 2:1 mean-motion resonant giant planets, which can masquerade as a single eccentric object \citep{Yahalomi2026}. However, producing an apparent pile-up near $e=0.5$ would require a substantial population of 2:1 resonant pairs with a precise $0.45\pm0.05$ mass ratio. For reference, 2:1 resonant pairs in the Doppler-detected California Legacy Survey sample \citep[CLS;][]{Rosenthal2021} have mass ratios ranging from $0.3-1.1$, and are relatively rare in the sample. Thus, explaining the high-eccentricity super-giant population as an artifact of resonance would require an exceptionally fine-tuned underlying population.

To further test whether false positives might have contaminated our sample, we repeated the analysis using an ``extra-strict'' set of selection criteria: stellar magnitude $8 \leq \rm G_{mag} \leq 14$, host mass $M_1 = 0.6 - 1.0 M_\odot$, signal-to-noise $S/N > 10$, a full orbit covered by the 5.5 year Gaia baseline ($P < 2000$ days), orbital period not near one year ($P = 330 - 400$ days), and probability that the companion is dark $P_{\rm dark} > 0.99$. After making these cuts, 921 targets remained, or roughly half of the 1800-object Gaia Gold sample. We found that the results were unchanged for the brown dwarf desert and BD+LMS sub-populations. In the planetary-mass regime ($M_2 < 10~\Mjup$), the strength of the bimodality became weaker, but the shape of the $p(e)$ distribution was qualitatively similar. Along the $M_2$ axis, much of our ability to resolve fine structure was lost, due to the fact that our extra-strict criteria preferentially rejected the lowest-mass objects. Nevertheless, we could identify no degradation of our model beyond what would be expected from the substantially smaller sample size.

\subsection{Consideration of modeling biases}\label{subsec:discussion_model_bias}

We next considered the possibility that flaws in our methods could have shaped the eccentricity distribution in a way that makes a bimodal population appear. As discussed in \S \ref{sec:astrometry} and \S \ref{sec:ecc_bias}, we thoroughly vetted our astrometric orbit fitting software via injection-and-recovery tests to characterize any potential sources of bias. Our orbit fitting code was rigorously developed and tested \citep{Handley-CLSGaiaI, Handley-CLSGaiaII}, and we are confident in its efficacy. To further validate the quality of our astrometric orbit fits, we visually inspected the orbit fits and posterior pairs plots for all objects with $M_2 < 4~\Mjup$ or with more than $20\%$ of their $\{e, M_2\}$ posterior samples falling in the nominal Super-Giant regime ($e = 0.40 - 0.65, M_2 = 2-15~\Mjup$). We found no obvious problems with these orbit fits. The posteriors were a little broader and noisier compared to the general population --- as expected for low S/N targets --- but there was no apparent correlation between eccentricity and the presence of broad or noisy distributions.

We also considered whether our hierarchical model could have produced spurious features in the $p(e,M_2)$ distribution. To do so, we simulated 13,860 systems over a range of $M_1$, $M_2$, $P$, $e$, $q_0$, $\varpi$, $G_{\rm mag}$, and $S_N$ spanning the parameter space of the Gaia DR4 Gold sample, over a companion mass range $M_2 = 0.8 - 40~\Mjup$ (planets and brown dwarfs), and using the transit epochs of the real Gaia DR4 gold systems. Of these 13,860 simulated systems, 8146 passed emulation of the Gaia DR4 Gold selection criteria. From the 8146 passing systems, we drew bootstrapped populations of 656 objects each to generate synthetic populations, matching the number of objects and $M_2$, $P$, and $S/N$ distributions of the Gold sample below $M_2 < 23~\Mjup$. We enforced the agreement between the bootstrapped samples and the real distribution by requiring the Kolmogorov-Smirnov distance $D_{\rm KS} < 0.067$ ($p_{\rm KS} > 0.1$). To test various eccentricity distributions, we weighted each draw by injected eccentricity, matching the posterior mean values for our 2D ``Flexible Beta'' and ``RGB'' distributions derived in \S \ref{sec:model_comparison}. We also simulated a narrow Gaussian distribution with FWHM $\Delta e = 0.1$, with mean eccentricity at $e=0.3$, across all $M_2$, as well as a 50/50 mixture of two similarly narrow Gaussian distributions centered at $e = 0.1$ and $e = 0.5$. We simulated five realizations for each of the four different $p(e,M_2)$ distributions, for a total of 20 simulated populations.

For the single narrow Gaussian, our hierarchical histogram model successfully identified the true mean at $e=0.3$ to within $\pm 0.025$, approximately the resolution of our model grid. When comparing 1D parametric models, using the same suite of models as we tested in \S \ref{sec:model_comparison}, we found that the single Beta, Beta + Beta, and Gaussian + Rayleigh models performed well, but that the single Rayleigh and Half-Normal were too inflexible to match the true shape of the distribution. For the 50/50 narrow Gaussian mixture, the 2D histogram successfully fit the bimodality. The two-component 1D models successfully identified the bimodality ($\dwaic \approx 20$), but the one-component models were once again too inflexible. Notably, in the smallest mass bin $M_2 = 0.8{-}4~\Mjup$, even the flexible 1D models produced a unimodal rather than bimodal $p(e)$.

For the two physically-informed two-dimensional $p(e,M_2)$ distributions (Flexible Beta and RGB), our 2D histogram model successfully fit the correct joint distribution shape. However, when comparing 1D parametric models, we found \dwaic $\lesssim 2$ in all cases, indicating no preference for any model over the others. In hindsight, this non-detection is not surprising. Even if the true eccentricity distribution in nature consists of two narrow, well-defined modes, astrometric measurement error blurs the inferred eccentricities. Our histogram model, which imposes correlation in $e$ and $M_2$ via a GP prior on the logarithmic bin heights, then induces a second round of blurring. Thus, the Flexible Beta and RGB models we used to simulate the eccentricity distribution represent the true eccentricity distribution convolved with measurement and model uncertainty, rather than the undisturbed distribution.

We are encouraged by the fact that false negatives (no detection of multiple features) appear to be a more common outcome of our analysis than false positives (spurious detections of non-existent features). So, although the formal significance of the giant/super-giant eccentricity bimodality in the real Gaia DR4 Gold sample remains moderate at $\dwaic = 12.5 \pm 7.0$, we do not believe this provisional detection to be a modeling artifact. Although we acknowledge that the astrophysical reality of this feature has not yet been conclusively demonstrated, in the discussion that follows, we explore possible explanations for the bifurcated eccentricity distribution between giant and super-giant planets under the assumption that the distinction is physically meaningful.

\subsection{Do super-giant planets form via core accretion or gravitational instability?}

An open question in planet formation theory is whether the largest giant planets form via bottom-up core accretion \citep{Pollack1996} or via top-down gravitational instability \citep{Boss1997}. Core accretion predicts a positive correlation between planet mass and host star metallicity, [M/H] \citep{ida2004, mordasini2012}, whereas gravitational instability needs no such correlation \citep{boss2002, boss2026}. So, comparing the [M/H] distribution of our eccentricity-identified giant planet and super-giant planet populations provides a powerful diagnostic for testing these theories \citep[e.g.,][]{ribas2007, ma2014, matasanchez2014, maldonado2017, santos2017, schlaufman2018, giacalone2026, Segransan2026}.

Using our joint distribution $p(e,M_2)$, we defined nominal regions of mass-eccentricity space which correspond to giant planets ($M_2 = 0.8{-}8~\Mjup,\ e = 0.075-0.325$), super-giant planets ($M_2 = 2{-}15~\Mjup,\ e = 0.405-0.655$), the brown dwarf desert ($M_2 = 10{-}40 ~\Mjup$, excluding eccentricities covered by super-giants) and BD+LMS ($M_2 > 40~\Mjup$). The eccentricity ranges for giant and super-giant planets are $\Delta e = 0.25$ centered on the two $p(e)$ modes in the planetary mass regime. We assigned each object to one of the four groups based on which region of $p(e,M_2)$ space contained at least $50\%$ of the object's joint ${e,M_2}$ samples; if no region contained a majority of samples, the object was not assigned to a group. Using these rules, we identified 126 giant planets, 126 super-giant planets, 198 desert objects, and 1029 BD+LMS; 321 objects were assigned to no sub-population. A list of objects identified as giant or super-giant planets is presented in Table \ref{tab:planets}.

\begin{deluxetable}{lccc}
\tablecaption{Masses and eccentricities of candidate Giant and Super-Giant Planets \label{tab:planets}}
\tablehead{
\colhead{Gaia DR4 ID} & \colhead{$M_2$} & \colhead{$e$} & \colhead{Type} \\
\colhead{} & \colhead{($\Mjup$)} & \colhead{} & \colhead{}
}
\startdata
23383588665849088 & $11.32^{+2.48}_{-1.92}$ & $0.533^{+0.096}_{-0.129}$ & S \\
47817146513368832 & $5.66^{+1.03}_{-0.87}$ & $0.144^{+0.188}_{-0.121}$ & G \\
59404006204840320 & $7.38^{+0.50}_{-0.44}$ & $0.469^{+0.118}_{-0.052}$ & S \\
66690710282089856 & $6.34^{+0.85}_{-0.77}$ & $0.312^{+0.123}_{-0.162}$ & G \\
107114427073651584 & $7.17^{+1.11}_{-0.89}$ & $0.605^{+0.120}_{-0.119}$ & S \\
180905465620289024 & $5.90^{+0.75}_{-0.70}$ & $0.550^{+0.088}_{-0.126}$ & S \\
193705911271296384 & $13.29^{+1.83}_{-1.13}$ & $0.381^{+0.161}_{-0.070}$ & S \\
200021510356693120 & $10.91^{+0.79}_{-0.77}$ & $0.500^{+0.151}_{-0.141}$ & S \\
231618931920424704 & $10.33^{+1.10}_{-1.09}$ & $0.483^{+0.046}_{-0.058}$ & S \\
235907645740491904 & $3.02^{+0.48}_{-0.45}$ & $0.106^{+0.121}_{-0.105}$ & G
\enddata
\tablecomments{$M_2$ reports the median and 16th--84th percentile; $e$ reports the mode and 68\% highest density interval. Type is ``G'' for Giant Planets and ``S'' for Super-Giant Planets. The full table is available in machine-readable format. A portion is shown here for guidance regarding its form and content.}
\end{deluxetable}

\begin{figure}
    \centering
    \includegraphics[width=\columnwidth]{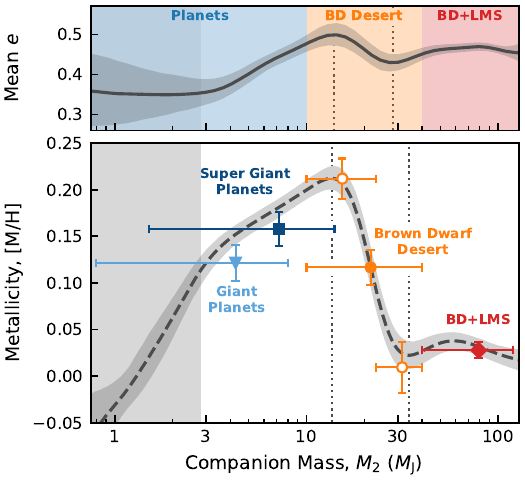}
    \caption{Top: mean eccentricity $\e$ as a function of companion mass $M_2$. The black line denotes the median of $\e$ at each $M_2$, with 16th--84th percentiles shown as a shaded band. The vertical dotted lines at $13.9 ~\Mjup$ and $28.1 ~\Mjup$ mark the local minimum and maximum in the brown dwarf desert. Colors indicate each object class, and the gray shaded region below $2.8 ~\Mjup$ indicates the low-completeness region. Bottom: Host star metallicity [M/H] as a function of $M_2$. The dashed black line is the running mean [M/H], calculated using a Gaussian filter with FWHM = $0.3$ dex. Filled colored points show the mean [M/H] and uncertainty on the mean for each object class. The open orange circles split the brown dwarf desert into low mass ($M_2 = 10-23 ~\Mjup$) and high mass ($M_2 = 23-40 ~\Mjup$) halves. All points lie well within $1\sigma$ overlap of the running mean. The vertical dotted lines at $13.6 ~\Mjup$ and $34.1 ~\Mjup$ mark the local minimum and maximum of the running mean [M/H]. The local min/max of $\e$ and [M/H] are close in $M_2$, suggesting the two phenomena may be connected.}
    \label{fig:metallicity}
\end{figure}

We next computed the mean metallicity [M/H] for objects in each of the nominal groups. We find that the giant planets have [M/H] $= +0.121 \pm 0.019$, the super-giants have [M/H] $= +0.126 \pm 0.018$, the brown dwarf desert has mean [M/H] $= +0.112 \pm 0.019$, and BD+LMS has mean [M/H] $= +0.028 \pm 0.009$. Figure \ref{fig:metallicity} shows these metallicities plotted against a running mean [M/H] as a function of $M_2$. We found that the metallicities of the giant and super-giant planets match expectations for metallicity based on $M_2$ alone (i.e., not considering eccentricity). The enhanced [M/H] for super-giant planets suggests that these objects likely formed by core accretion, rather than gravitational instability in the disk. The logic is that enhanced solid reservoirs (high metallicity) increase the likelihood that giant planet cores will form before the disk dissipates, leading to an expected correlation between $M_2$ and [M/H]. If, on the other hand, super-giant planets formed via gravitational instability, we would expect them to have comparable metallicity to the field (e.g., BD+LMS). 
This result differs from earlier studies, which found lower host metallicities above ${\sim}4$\,\Mjup\ \citep{ribas2007, santos2017} or above ${\sim}10$\,\Mjup\ \citep{schlaufman2018}. Two properties of our sample may explain the difference. The masses are true masses, so more massive companions at low inclination do not contaminate the planetary bins, and the host stars span a narrow range of mass, whereas the massive planets of \citet{santos2017} orbit more massive stars.
As previously noted by \citetalias{Segransan2026} (\citeyear{Segransan2026}), the fact that occurrence and metallicity drop precipitously across the brown dwarf desert suggests an upper tail to planet formation at ${\sim}15~\Mjup$. Our eccentricity analysis supports this conclusion, identifying a local maximum in mean eccentricity at $M_2 = 13.9~\Mjup$, commensurate with the mean metallicity maximum at $M_2 = 13.6~\Mjup$. The coincidence of this limit with the onset of deuterium burning \citep{Spiegel2011} is intriguing but probably not physically meaningful.

The trends in $\e$ and [M/H] suggest a picture of planet formation wherein metal-rich disks form planets with masses up to ${\sim}15~\Mjup$, and the eccentricities of the most massive planets are then excited, either by planet--planet scattering \citep{FordRasio2008, Chatterjee2008, JuricTremaine2008} or by secular perturbations \citep{petrovich2016, weldon2025}. However, producing bimodality requires some sort of threshold process to induce a transition. Given that planet-planet scattering and secular perturbations vary smoothly in intensity as a function of mass, it seems unlikely that they are responsible for the eccentricity bifurcation between giant and super-giant planets. What, then, could cause this phenomenon?

\subsection{A physical origin for the mass-eccentricity distribution of giant planets}

Figure \ref{fig:mean_mode_e} shows that the dominant mode of $p(e)$ switches from $e \approx 0.2$ to $e \approx 0.53$ at a planet-to-star mass ratio of $q \sim 0.0044$, or $M_2 = 3.7$\,\Mjup\ for a 0.8\,\Msun\ star at the middle of the Gold sample. This value is close to two characteristic scales of planet--disk interaction. First, hydrodynamic simulations show that a planet with $q \gtrsim 0.003$ opens a gap wide enough for the adjacent disk to become eccentric \citep{kley2006, Teyssandier2017}. Second, a planet of this mass is comparable to the mass of gas near its orbit. The local disk mass, $4\pi\Sigma a^2$, is 2--5\,\Mjup\ at $a = 1$--4\,au in the minimum-mass solar nebula \citep{Hayashi1981}, and the total masses of protoplanetary disks are typically 0.2--0.6\% of the stellar mass, with a scatter of 0.7\,dex \citep{Andrews2013}. We therefore hypothesize that the two populations reflect a transition in planet--disk dynamics that occurs when the planet mass exceeds the local disk mass. Below this threshold the disk governs the orbit of the planet, and above it the planet governs the nearby disk. This distinction is established for orbital migration \citep{SyerClarke1995, Ivanov1999}; we propose that it also applies to eccentricity. Because the threshold depends on the surface density, viscosity, and temperature of each disk, the transition should occur over a range of $M_2$, and the giant and super-giant populations should overlap in mass, as we observe.

In the classical theory, a planet exchanges angular momentum with its disk at resonances, some of which excite the eccentricity of the planet and some of which damp it \citep{GoldreichTremaine1980}. For a planet embedded in the disk, damping wins. When the planet opens a gap, excitation and damping become nearly equal, and the eccentricity can grow from a small initial value \citep{Goldreich2003}. A more massive planet opens a wider gap, and above $q \approx 0.003$ a spiral wave launched at the 1:3 Lindblad resonance makes the disk itself eccentric \citep{papaloizou2001, kley2006, Teyssandier2017}. In simulations, however, the eccentricity of the planet remains modest: $e \approx 0.1$ or less for planets of 1--3\,\Mjup\ \citep{DAngelo2006, duffell2015}, and $e \approx 0.1$--0.25 only for companions above ${\sim}20$\,\Mjup\ \citep{papaloizou2001}. The classical theory thus gives a threshold near the observed transition, but not the eccentricities of the super-giant planets.

Hydrodynamic simulations agree with the sense of the transition that we observe, even if the exact eccentricities differ. Eccentricity growth is stronger for more massive planets: embedded planets of 1\,\Mjup\ reach $e \approx 0.02$ and those of 2--3\,\Mjup\ reach $e \approx 0.1$ \citep{DAngelo2006}, and the growth rate inside a cavity is nearly proportional to the planet mass \citep{Romanova2023}. Growth is also stronger when there is less gas near the orbit of the planet. A planet with $q = 0.013$ that clears its own gap reaches $e \approx 0.12$--0.14 \citep{Rosotti2017, ragusa2018}, whereas planets inside a low-density cavity reach $e \approx 0.35$--0.75 \citep{Debras2021, Romanova2023}. However, the response is not smooth. Besides the switch of the disk to an eccentric state at $q \approx 0.003$, a Jupiter-mass planet in a cavity stays at $e \approx 0.02$ when the gas is depleted by a factor of 200, but reaches $e \approx 0.35$ when the factor is 1000 \citep{Debras2021}. Such switches can separate planets into two populations, although the simulated eccentricities are less certain. The simulations with a cavity span the eccentricities of the super-giant planets, but they impose the cavity, and those in which the planet clears its own gap give lower values. Some models also disagree: short simulations found no growth for a 5\,\Mjup\ planet \citep{Dunhill2013}.

Giant planets must pass two barriers as they grow. The first is set by the lifetime of the disk: a core must reach $M_{\rm core} \sim 10\,M_\oplus$ and accrete a comparable mass of gas to start runaway accretion before the gas dissipates \citep{Pollack1996}. The second is set by the gap that the planet opens \citep{LinPapaloizou1986}. Gas continues to flow through the gap onto a 1\,\Mjup\ planet, but the flow decreases as the gap widens. It is strongly reduced near 6\,\Mjup,  suggesting an upper mass limit near 10\,\Mjup\ \citep{Lubow1999}. The first barrier therefore depends on the reservoir of solids ($M_{\rm disk} \times$ [M/H]), and the second depends on planet--disk interactions. The first barrier appears to leave a mark on the eccentricity distribution: planets larger than Neptune have $e \sim 0.2$, while smaller planets have $e \sim 0.05$ \citep{Gilbert2025}. Our results suggest that the second barrier leaves a mark as well. Planets whose growth stops at the gap keep $e \sim 0.2$, and planets that grow beyond it reach $e \sim 0.55$. Growth in mass and growth in eccentricity may be linked, because accretion onto the planet increases when the disk becomes eccentric \citep{kley2006} and when the orbit of the planet becomes eccentric \citep{DAngelo2006}. This picture agrees with two other properties of our sample.
The giant and super-giant planets have the similar mean metallicities, as expected if only the first barrier depends on solids, and the super-giant population ends near the mass at which accretion through the gap stops.
The metallicities do not support formation of the super-giants by fragmentation, which \citet{ribas2007} proposed from a marginal decrease of host metallicity with planet mass, and they contrast with the lower metallicities of companions above the brown dwarf desert.

\section{Conclusions} \label{sec:conclusions}

We presented an analysis of the Gaia DR4 Gold sample \citepalias{Segransan2026} in the companion mass-eccentricity plane using a hierarchical Bayesian model. We found evidence for two distinct populations in the planetary-mass regime: giant planets, which have $M_2 \lesssim 6 \, M_{\rm Jup}$ and $e \approx 0.1{-}0.3$, and super-giant planets, which have  $M_2 \approx 3{-}13 \, M_{\rm Jup}$ and $e \approx 0.45{-}0.65$. The $e$ distribution of the latter is distinct from the relatively broad $e$ distribution of brown dwarfs and low-mass stars ($e \approx 0.1{-}0.8$). We performed a series of tests to demonstrate the robustness of our findings against biases caused by detection sensitivity, orbit fitting, and false positive contamination.

Many exoplanet population trends are continuous, because the process behind them changes smoothly with a system parameter. For example, giant-planet occurrence increases steadily with host-star metallicity, as the solid surface density sets the rate of core growth \citep{Santos2004, FischerValenti2005}, and planet--planet scattering gives a broad, smoothly varying eccentricity distribution \citep{JuricTremaine2008, Chatterjee2008}. In contrast, discontinuous features usually point to a threshold or to distinct physical regimes. Examples are the radius valley, where close-in planets either keep or lose their H/He envelopes \citep{Fulton2017, Owen2017}, and the increase in giant-planet occurrence beyond $\sim$1\,au, which agrees with an enhancement of solid surface density at the snow line \citep{Cumming2008, Fulton2021}. 

The gap we find between the eccentricities of giant and super-giant planets suggests a threshold process rather than a smooth dependence on mass. Planet--planet scattering is an unlikely cause, because it produces a continuous eccentricity distribution and our sample contains only single-giant systems. 
A more natural threshold is gap opening. Above a planet-to-star mass ratio of $q \approx 0.003$, about 2--3\,\Mjup\ for our host stars, the gap is wide enough for the disk to become eccentric \citep{kley2006, Teyssandier2017}, and the 3:1 Lindblad resonance can then excite the planetary eccentricity faster than corotation resonances damp it \citep{papaloizou2001, Goldreich2003}. The outcome depends on the gas mass near the planet. Planets embedded in the disk reach only $e \lesssim 0.25$ \citep{papaloizou2001, DAngelo2006, duffell2015}, but the late-time eccentricity is higher in the less massive disk \citep{ragusa2018}, and planets inside a cavity can reach $e \approx 0.4$--0.75 (\citealt{Debras2021, Romanova2023}; but see \citealt{Dunhill2013}). Because the threshold also depends on disk viscosity and temperature \citep{kley2006}, the two classes should overlap in mass, as we observe.
The slightly higher metallicities of the super-giants agree with this picture, because metal-rich disks can form more massive planets that cross the threshold. They do not support formation of the super-giants by fragmentation, which \citet{ribas2007} proposed from a marginal decrease of host metallicity with planet mass, and they contrast with the stellar-like metallicities of brown dwarfs \citep{schlaufman2018, giacalone2026}.

Just as the population of small planets is separated by a radius valley, it now appears that the population of giant planets may be separated by an eccentricity valley.  We look forward to future work that will confirm or refute the existence of this  feature and explore the physical mechanisms that drive it.

\begin{acknowledgments}
We thank Konstantin Batygin, Judah Van Zandt, and Zephyr Penoyre for helpful discussions. G.J.G acknowledges support from the Gordon \& Betty Moore Foundation. L.B.H. acknowledges support from the National Science Foundation through the Graduate Research Fellowship Program under Grant No. 2139433. This work was supported by NASA Keck PI Data Award 80NSSC25K0188, administered by the NASA Exoplanet Science Institute. 

This work made use of generative AI tools (Anthropic Claude Opus 5.5). These tools were used primarily as coding assistants and as search tools to aid in literature review and proofreading. All writing was performed by the authors. The authors take full responsibility for the quality and accuracy of the analysis and manuscript.

This work has made use of data from the European Space Agency (ESA) mission Gaia (\url{https://www.cosmos.esa.int/gaia}), processed by the Gaia Data Processing and Analysis Consortium (DPAC, \url{https://www.cosmos.esa.int/web/gaia/dpac/consortium}). Funding for the DPAC has been provided by national institutions, in particular the institutions participating in the Gaia Multilateral Agreement.

\end{acknowledgments}

\begin{contribution}

G.J.G. led the experimental design, statistical analysis, physical interpretation, and manuscript preparation. A.W.H. advised and assisted with all aspects of the project. L.B.H. developed the astrometric orbit fitting code and assisted in the analysis, interpretation, and manuscript preparation. S.G. assisted on analysis, interpretation, and manuscript preparation.

\end{contribution}

\facilities{Gaia}

\software{astropy \citep{astropy2013, astropy2018, astropy2022} numpy \citep{numpy2020}, scipy \citep{scipy2020}}



\bibliography{gold_ecc}{}
\bibliographystyle{aasjournalv7}



\end{document}